\documentclass[10pt,prl,aps,superscriptaddress,nofootinbib,twocolumn,floatfix]{revtex4-1}
\usepackage{amsmath,amssymb,amsthm,mathtools}
\usepackage{graphicx,mathpazo,enumitem,needspace}
\usepackage{hyperref}
\DeclareMathOperator{\Tr}{Tr}
\newcommand{\ket}[1]{\lvert #1\rangle}
\newcommand{\bra}[1]{\langle #1\rvert}

\newtheorem{thm}{Theorem}

\newtheorem{smthm}{Theorem}
\newtheorem{smlemma}{Lemma}
\newtheorem{smproposition}{Proposition}
\newtheorem{smcorollary}{Corollary}
\newtheorem{smdefinition}{Definition}

\newcommand{\papertitle}{Classical simulation of a stabilizer qubit requires excess distinguishability}
\begin{document}
\title{\papertitle}
\author{Soumyabrata Hazra}
\affiliation{CQST and CCNSB, International Institute of Information Technology Hyderabad, Telangana 500032, India}
\author{Debashis Saha}
\affiliation{Department of Physics, School of Basic Sciences, Indian Institute of Technology Bhubaneswar, Odisha 752051, India}
\author{Shantanav Chakraborty}
\affiliation{CQST and CSTAR, International Institute of Information Technology Hyderabad, Telangana 500032, India}
\begin{abstract}
The preparation and measurement statistics of a single stabilizer qubit admit a noncontextual model. We exhibit two Pauli eigenstates and two Pauli measurements for which every ontological model reproducing the outcome probabilities makes either the states or the measurements more distinguishable than stabilizer procedures allow. A single outcome identifies the chosen preparation--measurement pair with certainty, although stabilizer procedures cannot perfectly distinguish the two states or the two measurements when tested separately. In every ontological model of these statistics, either the underlying state identifies the preparation with certainty or the measurements give opposite outcomes with certainty on some underlying state. We derive a tight bound on the probability of identifying the chosen pair in models that preserve both discrimination limits. Every pair of distinct nonorthogonal pure stabilizer states gives a violation of this bound with suitable Pauli measurements, even when arbitrary quantum probes and tests are allowed. For unrestricted discrimination, we determine the exact maximum probability of identifying the chosen pair. Qubits attain it for every pair of discrimination limits. This maximum exceeds the ontological bound whenever both limits allow an advantage over random guessing but rule out perfect discrimination. With stabilizer procedures, a single qubit attains the largest violation allowed by any operational theory.
\end{abstract}

\maketitle

No measurement on a single copy can identify with certainty which of two nonorthogonal quantum states was prepared~\cite{Helstrom1969}. In a classical simulation based on an ontological model, a preparation samples an underlying state and a measurement assigns outcome probabilities to that state. If the preparation distributions overlap, even an observer who knows the underlying state cannot always identify the preparation~\cite{HarriganSpekkens2010,Barrett2014epistemic}. One use of a measuring device likewise need not reveal which of two measurements it performs~\cite{PhysRevA.90.052312,PhysRevA.111.022221}. \emph{Can a classical simulation of a stabilizer qubit reproduce its outcome probabilities while preserving the minimum error in identifying a preparation and in identifying a measurement?}

Stabilizer circuits admit efficient classical simulation~\cite{PhysRevA.70.052328}. Single-qubit stabilizer preparations and measurements also admit a noncontextual model~\cite{Spekkens2007toy,WallmanBartlett2012,lillystone2019contextuality}. In accord with Leibniz's principle of the identity of indiscernibles, such a model assigns identical descriptions to procedures that no allowed experiment can distinguish~\cite{PhysRevA.71.052108}. Bounded ontological distinctness extends this principle to partly distinguishable procedures~\cite{Chaturvedi2020quantum}. Reading the underlying state must give no advantage over the best measurement for identifying the preparation. Choosing that state as a probe must give no advantage over the best allowed probe for identifying the measurement.

Two Pauli eigenstates and two Pauli measurements suffice to rule out a simulation satisfying both requirements. We measure $Z$ on its $+1$ eigenstate or $X$ on its $+1$ eigenstate, with equal probabilities. Assigning distinct labels to the two $+1$ outcomes identifies the experiment with certainty, although stabilizer procedures cannot perfectly distinguish the states or the measurements. In every ontological model of these outcomes, either the underlying state identifies the preparation with certainty or the measurements give opposite outcomes with certainty on some underlying state. For models preserving both discrimination limits, we derive a tight bound on the probability of identifying the experiment from its outcome. With stabilizer probes and tests, this single qubit attains the largest violation allowed by any operational theory.

The restriction on measurement discrimination is essential here. Access to the underlying state can improve discrimination among three qubit preparations, and a suitable underlying state perfectly distinguishes distinct binary projective measurements in models with deterministic responses~\cite{Chaturvedi2020quantum}. For two pure qubit states and their equal mixture, knowing the underlying state can improve the score in a game that rewards declining to guess~\cite{Ray2026epistemic}. With only two preparations and a guess required on every run, the observed probabilities admit an ontological model preserving the minimum discrimination error~\cite{Tavakoli2022informationally}.

For two pure stabilizer states with arbitrary prior probabilities, we show that the minimum error under stabilizer procedures equals the smaller prior probability times the squared overlap of the states. Measuring the commuting Pauli observables that define the more probable state attains this minimum even among adaptive tests. For every distinct nonorthogonal pair, we find anticommuting Pauli observables whose measurements give a violation.

These stabilizer experiments still violate the bound when discrimination allows arbitrary quantum probes and tests. We then optimize over the preparations and measurements, subject to upper bounds $D_P,D_M$ on their respective guessing probabilities. With $\theta_j=\arcsin(2D_j-1)$ for $j=P,M$, the maximum probability of identifying the experiment is $[1+\sin(\theta_P+\theta_M)]/2$ for $\theta_P+\theta_M<\pi/2$. For $\theta_P+\theta_M\geq\pi/2$, the maximum is one. Pure qubit states and projective measurements attain the optimum over all finite-dimensional quantum systems.

As an application, we give a test for noncommutativity. A violation at independently established upper bounds on both unrestricted guessing probabilities certifies that the two prepared states do not commute and neither do the two outcome-$1$ effects.
\par\smallskip\noindent
\textbf{Distinguishability of preparations and measurements:~}A preparation $P_x$ followed by a binary measurement $M_y$ gives outcome $z$ with probability $p(z|x,y)$, where $x,y,z\in\{1,2\}$. To distinguish the preparations, an observer chooses a measurement and guesses $x$ from its outcome. To distinguish the measurements, the observer chooses a probe and guesses $y$ from the reported outcome after the measured system is discarded. With equal priors and one use of the unknown device, the optimal success probabilities are
\begin{align}
 D_P^O&=\frac12\sup_M\sum_{z\in\mathcal Z_M}\max_{x=1,2}p(z|P_x,M),
 \label{op_dp}\\
 D_M^O&=\frac12\sup_P\sum_{z=1,2}\max_{y=1,2}p(z|P,M_y),
 \label{op_dm}
\end{align}
where $\mathcal Z_M$ is the outcome set of $M$. The superscript $O$ specifies the allowed procedures, $\mathrm{STAB}$ for stabilizer discrimination and $\mathrm{Q}$ for unrestricted quantum discrimination. The four probabilities $p(1|x,y)$ need not determine either optimum.

In an ontological model, $P_x$ assigns a probability $\mu_x(\lambda)$ to the underlying state $\lambda$, on which $M_y$ gives outcome~1 with probability $\xi_y(\lambda)$. Thus $p(1|x,y)=\sum_\lambda\mu_x(\lambda)\xi_y(\lambda)$, with densities and integrals relative to a common measure for general distributions. Observing $\lambda$ when identifying a preparation, or choosing $\lambda$ as a probe when identifying a measurement, gives
\begin{align}
 D_P^\Lambda&=\frac12\sum_\lambda\max\{\mu_1(\lambda),\mu_2(\lambda)\},
 \label{dis_p}\\
 D_M^\Lambda&=\frac12\left(1+\sup_\lambda|\xi_1(\lambda)-\xi_2(\lambda)|\right).
 \label{dm_cons}
\end{align}
A measurement outcome can reveal no more about the preparation than $\lambda$ itself. An allowed probe averages the two measurement responses over its distribution of underlying states. Hence $D_P^O\leq D_P^\Lambda$ and $D_M^O\leq D_M^\Lambda$. Bounded ontological distinctness for these pairs requires equality in both relations~\cite{Chaturvedi2020quantum}.

We choose $x$ uniformly, apply $M_x$ to $P_x$, and use the outcome $z$ as our guess for $x$. Our witness for excess distinguishability is $\mathcal W=2\Pr(z=x)$, twice the probability of a correct guess.
\begin{thm}
Let $D_P,D_M\in[1/2,1]$. Every ontological model of two preparations and two binary measurements satisfying $D_P^\Lambda\leq D_P$ and $D_M^\Lambda\leq D_M$ obeys
\begin{equation}
 \mathcal W:=p(1|1,1)+p(2|2,2)
 \leq2-4(1-D_P)(1-D_M).
 \label{eq:222-classical-bound}
\end{equation}
\end{thm}
The common mass of the preparation distributions is $\sum_\lambda\min\{\mu_1(\lambda),\mu_2(\lambda)\}\geq2(1-D_P)$. On the common part the error probabilities sum to $1-\xi_1(\lambda)+\xi_2(\lambda)\geq2(1-D_M)$ by Eq.~\eqref{dm_cons}. The common part therefore contributes at least $4(1-D_P)(1-D_M)$ to $2-\mathcal W$. In Sec.~\ref{app: proof_of_thm_1} of the Appendix, we construct a model attaining equality for every pair of bounds.

When $M_x$ returns outcome $x$ with certainty for each $P_x$, every ontological model satisfies
\begin{equation}
 \mathcal W=2\quad\Longrightarrow\quad
 D_P^\Lambda=1\quad\text{or}\quad D_M^\Lambda=1.
 \label{eq:letter-perfect-alternative}
\end{equation}
Disjoint preparation distributions allow an observer to identify $x$ from $\lambda$. If they overlap, the two measurements must give opposite outcomes with certainty almost everywhere on their common part.

\textit{A single-qubit realization.---}A stabilizer qubit attains $\mathcal W=2$ with imperfectly distinguishable preparations and measurements. The states are $\rho_1=\ket0\bra0$ and $\rho_2=\ket+\bra+$, and the measurements are
\begin{equation}
 M_1=\left\{\frac{I+Z}{2},\frac{I-Z}{2}\right\},\quad
 M_2=\left\{\frac{I-X}{2},\frac{I+X}{2}\right\}.
 \label{eq:letter-single-qubit-realization}
\end{equation}
The $+1$ outcomes of $Z$ and $X$ carry labels $1$ and $2$, respectively. The Born rule gives
\begin{equation}
 [p(1|x,y)]_{x,y}=\begin{pmatrix}1&1/2\\[1pt]1/2&0\end{pmatrix},
 \qquad \mathcal W=2.
 \label{eq:letter-pauli-table}
\end{equation}

The optimal measurement for distinguishing $\ket0$ from $\ket+$~\cite{Helstrom1969} lies outside the stabilizer subtheory. A finite stabilizer procedure may use stabilizer ancillas, Clifford unitaries, Pauli measurements, and classical randomness. It may discard qubits and choose measurements according to earlier outcomes. Section~\ref{app:single-qubit-pauli-axis-reduction} of the Appendix shows that every such single-qubit test reduces to choosing a Pauli axis at random and processing its outcome classically. Measuring $Z$ and guessing $\ket0$ on $+1$ and $\ket+$ on $-1$ succeeds with probability $3/4$. Measuring $X$ does equally well, and $Y$ gives no information.

For a stabilizer probe $\rho$, the outcome-$1$ probabilities of $M_1$ and $M_2$ differ by $\Tr[\rho(X+Z)]/2$. The difference has magnitude at most $1/2$ on every Pauli eigenstate and hence on every stabilizer mixture. For $\ket0$ the difference is $1/2$, so Eq.~\eqref{op_dm} gives success probability $3/4$. Section~\ref{app:assisted-measurement-discrimination} of the Appendix shows that measuring an entangled reference after learning the outcome cannot improve this probability. Thus
\begin{equation}
 D_P^{\mathrm{STAB}}=D_M^{\mathrm{STAB}}=\frac34.
 \label{eq:letter-elementary-values}
\end{equation}
A model preserving both limits would obey $\mathcal W\leq7/4$ by Eq.~\eqref{eq:222-classical-bound}.

\begin{figure*}[t]
\centering
\includegraphics[width=\textwidth]{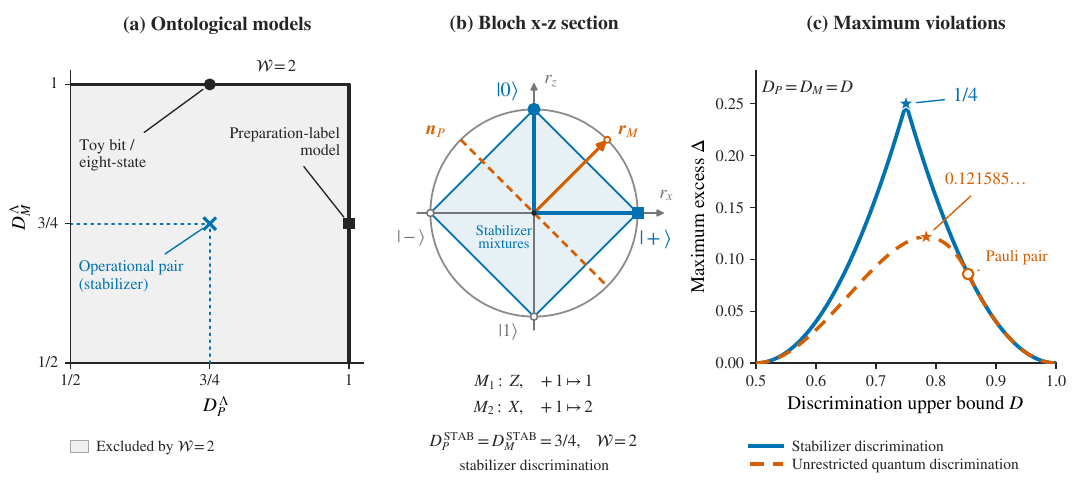}
\caption{For two equally likely experiments indexed by $i=1,2$, the probability that outcome $z$ identifies the chosen experiment is $\mathcal W/2=\Pr(z=i)$. Assigning labels $1$ and $2$ to the $+1$ outcomes of $Z$ on $\ket0$ and $X$ on $\ket+$, respectively, gives $\mathcal W=2$. (a) $D_P^\Lambda$ and $D_M^\Lambda$ are the optimal probabilities of identifying the preparation by observing the underlying state and the measurement by choosing that state as a probe. The thick edges show that $\mathcal W=2$ requires $D_P^\Lambda=1$ or $D_M^\Lambda=1$. With stabilizer tests and probes, both optimal guessing probabilities are $3/4$ (cross). The circle marks the toy-bit and eight-state models~\cite{Spekkens2007toy,WallmanBartlett2012}, and the square the model whose underlying state is the preparation label. (b) Stabilizer mixtures fill the diamond in the Bloch $x$--$z$ plane. The optimal unrestricted measurement for distinguishing the states has axis $\boldsymbol n_P$ (dashed). An optimal probe for distinguishing the measurements has Bloch vector $\boldsymbol r_M$ (arrow). (c) An ontological model with both guessing probabilities bounded by $D$ obeys $\mathcal W\leq2-4(1-D)^2$. The curves give the maximum excess $\Delta$ over this bound within the single-qubit stabilizer subtheory (solid) and unrestricted quantum theory (dashed). Stars mark the maxima over $D$. The open circle marks the Pauli experiment with unrestricted discrimination.}
\label{fig:quantum-gap}
\end{figure*}

Figure~\ref{fig:quantum-gap}(a) shows how either limit can be preserved separately. In Spekkens' toy bit~\cite{Spekkens2007toy}, the preparations are uniform on overlapping pairs of underlying states, giving $D_P^\Lambda=3/4$. On the shared state the measurements give opposite outcomes with certainty, so $D_M^\Lambda=1$. No allowed probe prepares it alone. Both operational guessing probabilities are $3/4$, so $\mathcal W=2$ exceeds the bound in Eq.~\eqref{eq:222-classical-bound} by $1/4$ in the toy bit as well. Using the preparation label $x$ as the underlying state and row $x$ of Eq.~\eqref{eq:letter-pauli-table} for the responses gives $(D_P^\Lambda,D_M^\Lambda)=(1,3/4)$. Section~\ref{app:separate-bod-models} of the Appendix derives these probabilities for both models.

\par\smallskip\noindent
\textbf{Largest possible violation:~}Could another operational theory give a larger violation with two preparations and two binary measurements? Testing the preparations with $M_1$ gives $|p(1|1,1)-p(1|2,1)|\leq2D_P^O-1$, and probing the measurements with $P_2$ gives $|p(1|2,1)-p(1|2,2)|\leq2D_M^O-1$. The triangle inequality gives
\begin{equation}
 \mathcal W\leq\min\{2,2D_P^O+2D_M^O-1\}.
 \label{eq:letter-universal-operational-bound}
\end{equation}
Subtracting the ontological bound in Eq.~\eqref{eq:222-classical-bound} and maximizing over $D_P^O,D_M^O$ gives
\begin{equation}
 \mathcal W-\bigl[2-4(1-D_P^O)(1-D_M^O)\bigr]\leq\tfrac14.
 \label{eq:universal-222-gap-bound}
\end{equation}
The derivation in Sec.~\ref{app:universal-operational-bound} of the Appendix shows that equality requires $D_P^O=D_M^O=3/4$ and $\mathcal W=2$. The Pauli experiment attains these values under stabilizer discrimination.

Can a stabilizer qubit still attain Eq.~\eqref{eq:letter-universal-operational-bound} at smaller discrimination bounds? Here $\mathcal W_{\mathrm{STAB}}^{\max}$ denotes the maximum of $\mathcal W$ under $D_P^{\mathrm{STAB}}\leq D_P$ and $D_M^{\mathrm{STAB}}\leq D_M$, and $\Delta_{\mathrm{STAB}}$ its excess over Eq.~\eqref{eq:222-classical-bound}.

\begin{thm}[Attainment of the universal operational bound]
\label{thm:single-qubit-stabilizer-saturation}
For $D_P,D_M\in[1/2,3/4]$, single-qubit stabilizer devices attain
\begin{equation}
 \mathcal W_{\mathrm{STAB}}^{\max}=2D_P+2D_M-1
 \label{eq:letter-stabilizer-universal-saturation}
\end{equation}
with $D_P^{\mathrm{STAB}}=D_P$ and $D_M^{\mathrm{STAB}}=D_M$. The excess over the bound in Eq.~\eqref{eq:222-classical-bound} is $(2D_P-1)(2D_M-1)$, so that
\begin{equation}
 \max_{(D_P,D_M)\in[1/2,3/4]^2}\Delta_{\mathrm{STAB}}=\frac14
 \label{eq:letter-stabilizer-box-maximum}
\end{equation}
at $D_P=D_M=3/4$.
\end{thm}
Here $P_1$ prepares $\ket0$ and $M_1$ measures $Z$. Preparation $P_2$ produces $\ket+$ with probability $s=4D_P-2$ and $\ket0$ otherwise. Independently, $M_2$ measures $X$ with probability $t=4D_M-2$ and $Z$ otherwise, using the labels in Eq.~\eqref{eq:letter-single-qubit-realization}. The observer has no access to either random choice. The two optimal discrimination probabilities are $1/2+s/4$ and $1/2+t/4$, and $\mathcal W=1+(s+t)/2$ attains Eq.~\eqref{eq:letter-stabilizer-universal-saturation}. For $D_P,D_M\geq3/4$, the original Pauli experiment already attains $\mathcal W=2$. In Sec.~\ref{app:single-qubit-stabilizer-maximum} of the Appendix, we derive the exact stabilizer maximum for arbitrary bounds and construct devices attaining it.

\par\smallskip\noindent
\textbf{Optimal stabilizer discrimination:~}To determine whether every distinct nonorthogonal pair of pure stabilizer states admits a violation, we first need the optimal probability of distinguishing the states with stabilizer procedures. Restricting the allowed measurements can increase the minimum discrimination error~\cite{zhu2024limitations}, and adaptive measurements can improve discrimination for some mixed stabilizer states~\cite{stratton2026quantum}. A pure $n$-qubit stabilizer state $\ket\chi$ is the unique common $+1$ eigenstate of $n$ independent commuting Pauli observables, which generate its stabilizer group $S_\chi$.

\begin{thm}[Exact stabilizer discrimination]
\label{thm:exact-pure-stabilizer-discrimination}
\label{lem:exact-pure-stabilizer-discrimination}
For pure $n$-qubit stabilizer states $\ket\psi,\ket\phi$ with priors $q,1-q$, the optimal success probability over finite stabilizer procedures is
\begin{equation}
 P_{\mathrm{STAB}}(q;\psi,\phi)
 =1-\min\{q,1-q\}|\langle\psi|\phi\rangle|^2.
 \label{eq:exact-pure-stabilizer-discrimination}
\end{equation}
An optimal test measures the generators of the more probable state and guesses that state if every outcome is $+1$. With equal priors either state may be tested.
\end{thm}

If $\ket\psi$ is the more probable state, the $+1$ projectors of its stabilizer generators multiply to $\ket\psi\!\bra\psi$. The test errs only on input $\ket\phi$, with conditional probability $|\langle\psi|\phi\rangle|^2$. At each step of an adaptive test, every outcome sequence possible for both preparations leaves two conditional states. We sum their squared overlaps, weighting each by the smaller of the two prior-weighted probabilities of its sequence. Pauli outcomes on a pure stabilizer state are deterministic or equiprobable. For these distributions, Cauchy--Schwarz implies that another Pauli measurement cannot decrease the sum. The sum starts at $\min\{q,1-q\}|\langle\psi|\phi\rangle|^2$, the error of the generator test, and its final value bounds the guessing error from below. Section~\ref{app:errorlowerbound} of the Appendix gives the full proof for adaptive tests.

Theorem~\ref{thm:exact-pure-stabilizer-discrimination} gives $D_P^{\mathrm{STAB}}<1$ for nonorthogonal pure stabilizer states with equal priors. A violation with $\mathcal W=2$ also requires two measurements that give opposite outcomes with certainty on their respective states yet are themselves imperfectly distinguishable. We obtain them from anticommuting Pauli observables, one fixing each state.

\begin{thm}[Violation for every distinct nonorthogonal pure stabilizer pair]
\label{thm:stabilizer-pair-activation}
Let $\ket\psi,\ket\phi$ be pure $n$-qubit stabilizer states with $0<|\langle\psi|\phi\rangle|<1$. Then $|\langle\psi|\phi\rangle|^2=2^{-k}$ for some $k\in\{1,\ldots,n\}$. There exist anticommuting Paulis $A\in S_\psi$ and $B\in S_\phi$ such that the measurements
\begin{equation}
 M_1=\left\{\frac{I+A}{2},\frac{I-A}{2}\right\},\quad
 M_2=\left\{\frac{I-B}{2},\frac{I+B}{2}\right\}
 \label{eq:stabilizer-pair-measurements}
\end{equation}
give $\mathcal W=2$. The stabilizer discrimination probabilities are $D_P^{\mathrm{STAB}}=1-2^{-(k+1)}$ and $D_M^{\mathrm{STAB}}=3/4$, including a retained stabilizer reference for measurement discrimination. At these probabilities, Eq.~\eqref{eq:222-classical-bound} gives the upper bound $2-2^{-(k+1)}$.
\end{thm}

The proof of Theorem~\ref{thm:stabilizer-pair-activation} applies Theorem~\ref{thm:exact-pure-stabilizer-discrimination} to the preparations and to the possible states of a retained reference. Section~\ref{app: proof of theorem 3} of the Appendix gives the detailed proof, with the calculation for a retained reference in Sec.~\ref{app:assisted-measurement-discrimination}. If the two stabilizer groups commuted elementwise, every element of $S_\phi$ would preserve the span of $\ket\psi$. Since each fixes $\ket\phi$ and $\langle\psi|\phi\rangle\ne0$, it would also fix $\ket\psi$. The states would then coincide. Thus an anticommuting pair exists, and a Clifford unitary maps it to $Z$ and $X$ on one qubit. The remaining qubits can be included in the reference. For a pure stabilizer probe, entanglement with the reference makes the measured qubit maximally mixed. Conditional on either outcome, the two possible reference states are equally likely and have squared overlap $1/2$. Theorem~\ref{thm:exact-pure-stabilizer-discrimination} therefore gives the same optimal success probability $3/4$ as for an unentangled probe.

\par\smallskip\noindent
\textbf{Unrestricted quantum discrimination:~}Arbitrary quantum probes and tests can raise the discrimination probabilities and hence the bound in Eq.~\eqref{eq:222-classical-bound}. Does the Pauli experiment still violate this bound? For two equiprobable states $\rho_1,\rho_2$ and two equiprobable binary measurements with outcome-$1$ effects $E,F$, the optimal discrimination probabilities are
\begin{equation}
 D_P^{\mathrm{Q}}= \tfrac12+\tfrac14\|\rho_1-\rho_2\|_1,
\quad D_M^{\mathrm{Q}} = \tfrac12\bigl(1+\|E-F\|_\infty\bigr),
\label{eq:letter-quantum-pm-discrimination}
\end{equation}
where $\|\cdot\|_1$ and $\|\cdot\|_\infty$ are the trace and operator norms~\cite{Helstrom1969,Watrous2018}. An eigenstate of $E-F$ with eigenvalue of largest absolute value is an optimal probe even when a retained reference is allowed~\cite{Tendick2023distancebased}.

For the Pauli devices in Eq.~\eqref{eq:letter-single-qubit-realization}, $\rho_1-\rho_2=(Z-X)/2$ and $E-F=(Z+X)/2$ determine the optimal measurement axis and probe in Fig.~\ref{fig:quantum-gap}(b). Both guessing probabilities rise to $(1+1/\sqrt2)/2$. At $\mathcal W=2$, the open circle in Fig.~\ref{fig:quantum-gap}(c) marks the excess $3/2-\sqrt2$ over Eq.~\eqref{eq:222-classical-bound}. Section~\ref{supp:largest-unrestricted-excess} of the Appendix shows that both unrestricted guessing probabilities are below one for the devices in Theorem~\ref{thm:stabilizer-pair-activation}. Each experiment therefore still violates Eq.~\eqref{eq:222-classical-bound} at $\mathcal W=2$.

When the preparations and measurements themselves may vary, we denote by $\mathcal W_Q^{\max}(D_P,D_M)$ the largest witness value in any finite dimension subject to $D_P^{\mathrm{Q}}\leq D_P$ and $D_M^{\mathrm{Q}}\leq D_M$.

\begin{thm}[Exact quantum maximum of $\mathcal{W}$]
\label{thm:general-composition-law}
For $D_P,D_M\in[1/2,1]$, let $\theta_j=\arcsin(2D_j-1)$ for $j=P,M$. Then
\begin{equation}
 \mathcal W_Q^{\max}=
 \begin{cases}
 1+\sin(\theta_P+\theta_M), & \theta_P+\theta_M<\pi/2,\\
 2, & \theta_P+\theta_M\geq\pi/2.
 \end{cases}
 \label{eq:general-composition-piecewise-law}
\end{equation}
Pure qubit preparations and projective measurements attain the maximum for every choice of $D_P,D_M$.
\end{thm}

The measurement constraint gives $\|\mathsf D\|_\infty\leq\sin\theta_M$ for $\mathsf D=E-F$. The witness also contains $\tfrac12\Tr[(\rho_1-\rho_2)\mathsf S]$, where $\mathsf S=E+F-I$. Positivity of $F$ and $I-E$ gives $-(I-\mathsf D)\preceq\mathsf S\preceq I-\mathsf D$. In Sec.~\ref{app:exact_quantum_maxima} of the Appendix, we combine an operator-norm estimate for this interval with $\tfrac12\|\rho_1-\rho_2\|_1\leq\sin\theta_P$ to bound $\mathcal W$ in any finite dimension.

For $\theta_P+\theta_M<\pi/2$, the Bloch vectors of $\rho_1$ and $E$ in an optimal qubit realization form an angle $\pi/2-(\theta_P+\theta_M)$, as do those of $\rho_2$ and $I-F$. The Born rule gives $\mathcal W=1+\sin(\theta_P+\theta_M)$. For pure qubit states at trace distance $\sin\theta_P$, choosing $E=\rho_1$ and $I-F=\rho_2$ gives $p(1|1,1)=p(2|2,2)=1$. These effects satisfy the measurement bound $\|E-F\|_\infty=\cos\theta_P\leq\sin\theta_M$ precisely when $\theta_P+\theta_M\geq\pi/2$.

Sec.~\ref{supp: quantum violation} of the Appendix proves that the quantum maximum in Eq.~\eqref{eq:general-composition-piecewise-law} exceeds the ontological bound in Eq.~\eqref{eq:222-classical-bound} whenever $1/2<D_P,D_M<1$. Figure~\ref{fig:quantum-gap}(c) shows the largest excess with stabilizer discrimination, $1/4$. Equality in Eq.~\eqref{eq:universal-222-gap-bound} requires $D_P=D_M=3/4$ and $\mathcal W=2$. For unrestricted discrimination, Sec.~\ref{supp:largest-unrestricted-excess} gives the largest excess, approximately $0.121585$ at $D_P=D_M\simeq0.783654$. Both unrestricted guessing probabilities for the Pauli devices exceed $3/4$. At $D_P=D_M=3/4$, Theorem~\ref{thm:general-composition-law} gives $\mathcal W_Q^{\max}=1+\sqrt3/2<2$.

\par\smallskip\noindent
\textbf{Certifying noncommutativity of preparations and measurements:~}A violation of Eq.~\eqref{eq:222-classical-bound} at independently established upper bounds on unrestricted discrimination implies $[\rho_1,\rho_2]\ne0$ and $[E,F]\ne0$ in every compatible finite-dimensional quantum realization. When the two states commute, each preparation is a mixture of states from a common eigenbasis $\{\ket{k}\}$. With $E_1=E$, $E_2=F$, the preparation probabilities $\mu_x(k)=\bra{k}\rho_x\ket{k}$ and the responses $\xi_y(k)=\bra{k}E_y\ket{k}$ give
\begin{equation}
 p(1|x,y)=\sum_k\mu_x(k)\xi_y(k).
 \label{eq:letter-commuting-representation}
\end{equation}
If the effects commute, we instead use their common eigenbasis. Either measurement can then be performed by measuring in this basis and giving outcome~1 with probability $\xi_y(k)$ conditional on $k$. Equation~\eqref{eq:letter-commuting-representation} therefore holds for arbitrary preparations in this case.

Measuring $\rho_x$ in this basis gives outcome $k$ with probability $\mu_x(k)$. Each basis state $\ket{k}$ is an allowed probe for distinguishing the measurements. Thus $D_P^\Lambda\leq D_P^{\mathrm{Q}}$ and $D_M^\Lambda\leq D_M^{\mathrm{Q}}$, so the model obeys Eq.~\eqref{eq:222-classical-bound}. The commuting qubit states and effects constructed in Sec.~\ref{supp:commuting-preparations-or-measurements} of the Appendix attain equality for every pair of bounds.

\textit{Discussion.---}With probability $\varepsilon$ the source replaces the Pauli eigenstate by $I/2$. Independently, the detector replaces its outcome by a uniformly random label with the same probability. All other probes and tests are ideal, which gives $\mathcal W=1+(1-\varepsilon)^2$. The noisy probabilities admit an ontological model respecting both stabilizer discrimination bounds exactly when $\varepsilon\geq1/5$. With unrestricted discrimination, Eq.~\eqref{eq:222-classical-bound} is violated exactly when $\varepsilon<1-2\sqrt2/3\simeq0.0572$. Section~\ref{app:two-preparation-noise} of the Appendix derives both thresholds and treats unequal noise rates.

Single-photon polarization can realize the Pauli preparations and measurements~\cite{Mazurek2016noncontextuality,Mazurek2021GPT}. For a known qubit, calibrated measurements can estimate $\rho_1-\rho_2$, and calibrated probe states can estimate $E-F$. Upper confidence bounds on $\|\rho_1-\rho_2\|_1$ and $\|E-F\|_\infty$ then give the two discrimination bounds in Eq.~\eqref{eq:letter-quantum-pm-discrimination}, independently of the frequencies used to estimate $\mathcal W$.

Stabilizer experiments with transformations can exhibit contextuality~\cite{Schmid2026noncontextuality}. Every ontological model of the Pauli experiment, including its noncontextual models~\cite{WallmanBartlett2012,lillystone2019contextuality}, makes at least one pair perfectly distinguishable. The observed uncertainty in that task must therefore arise from restrictions on observing or preparing the underlying state. For any two preparations and two binary measurements, Eq.~\eqref{eq:222-classical-bound} sets a minimum error of $2(1-D_P)(1-D_M)$ for identifying the chosen experiment in models respecting both discrimination bounds. When $D_P,D_M$ bound unrestricted discrimination, Eq.~\eqref{eq:general-composition-piecewise-law} determines the minimum error over all finite-dimensional quantum realizations.

\let\SMsavedaddcontentsline\addcontentsline
\renewcommand{\addcontentsline}[3]{}

\par\smallskip\noindent
\begin{acknowledgments}
SC and SH acknowledge support from the Ministry of Electronics and Information Technology (MeitY), Government of India, under Grant No. 4(3)/2024-ITEA. SC acknowledges funding from the National Quantum Mission, an initiative of the Department of Science and Technology, Govt of India, and the support provided by the Foundation for QC Innovation (FQCI), DST-NQM T-Hub at IISc Bengaluru, in facilitating this project. SC also acknowledges funding from Fujitsu Ltd, Japan, and IIIT Hyderabad via the Faculty Seed Grant. DS acknowledges support from STARS (STARS/STARS-2/2023-0809), Govt. of India.
\end{acknowledgments}

\let\addcontentsline\SMsavedaddcontentsline
\clearpage
\label{sec:letter-end}
\onecolumngrid
\setcounter{secnumdepth}{3}
\setcounter{section}{0}
\setcounter{subsection}{0}
\setcounter{equation}{0}
\setcounter{table}{0}
\setcounter{figure}{0}
\renewcommand{\thesection}{A\arabic{section}}
\renewcommand{\thesubsection}{\thesection\Alph{subsection}}
\renewcommand{\thesubsubsection}{\thesubsection.\arabic{subsubsection}}
\renewcommand{\theequation}{A\arabic{equation}}
\renewcommand{\thetable}{A\arabic{table}}
\renewcommand{\thefigure}{A\arabic{figure}}
\renewcommand{\theHsection}{supp.\arabic{section}}
\renewcommand{\theHsubsection}{supp.\arabic{section}.\arabic{subsection}}
\renewcommand{\theHsubsubsection}{supp.\arabic{section}.\arabic{subsection}.\arabic{subsubsection}}
\renewcommand{\theHequation}{supp.\arabic{equation}}
\renewcommand{\theHtable}{supp.\arabic{table}}
\renewcommand{\theHfigure}{supp.\arabic{figure}}
\makeatletter
\@removefromreset{equation}{section}
\def\p@subsection{}
\def\p@subsubsection{}
\makeatother
\begin{center}
{\large\bfseries Appendix}\\[6pt]
{\bfseries \papertitle}\\[4pt]
Soumyabrata Hazra, Debashis Saha, and Shantanav Chakraborty
\end{center}
\noindent In the Appendix, we provide detailed derivations of the main results of the article.

\section{Proof and attainment of the bound in Eq.~(\ref{eq:222-classical-bound})}
\label{app: proof_of_thm_1}

We prove the inequality in Eq.~\eqref{eq:222-classical-bound} for ontological models satisfying $D_P^\Lambda\leq D_P$ and $D_M^\Lambda\leq D_M$, where $D_P,D_M\in[1/2,1]$ and the discrimination probabilities are defined in Eqs.~\eqref{op_dp}--\eqref{dm_cons}. Choosing $D_P=D_P^O$ and $D_M=D_M^O$ tests whether one model can preserve both operational optima. Write $\mu_x$ for the preparation distributions and define
\begin{equation}
 h(\lambda):=\min\{\mu_1(\lambda),\mu_2(\lambda)\},
 \qquad e(\lambda):=\xi_1(\lambda),
 \qquad f(\lambda):=\xi_2(\lambda).
 \label{eq:222-binary-responses}
\end{equation}
For equal preparation priors, we have
\begin{align}
 D_P^\Lambda
 &=\frac12\sum_\lambda\max\{\mu_1(\lambda),\mu_2(\lambda)\}\nonumber\\ &=\frac{1}{2}\sum_{\lambda\in\Lambda}\big[\mu_1(\lambda)+\mu_2(\lambda)-\min(\mu_1(\lambda),\mu_2(\lambda))\big] \nonumber\\
 &=1-\frac12\sum_\lambda h(\lambda)\leq D_P.
 \label{eq:222-common-mass-identity}
\end{align}
The last line follows from normalization of the distributions $\mu_x(\lambda)$. Thus $\sum_\lambda h(\lambda)\geq2(1-D_P)$. For every ontic state, the measurement constraint gives
\begin{align}
 \frac12\bigl[\max\{e(\lambda),f(\lambda)\}
 +\max\{1-e(\lambda),1-f(\lambda)\}\bigr]
 &=\frac12\bigl[1+|e(\lambda)-f(\lambda)|\bigr]\nonumber\\
 &\leq D_M.
 \label{eq:222-response-distance-bound}
\end{align}
At a fixed $\lambda$, suppress its argument. Since $e\leq1$, $1-f\leq1$, and $e-f\leq2D_M-1$, we have
\begin{align}
 \mu_1e+\mu_2(1-f)
 &=h(1+e-f)+(\mu_1-h)e+(\mu_2-h)(1-f)\nonumber\\
 &\leq2D_Mh+\mu_1+\mu_2-2h\nonumber\\
 &=\mu_1+\mu_2-2(1-D_M)h.
 \label{eq:222-pointwise-bound}
\end{align}
Summing over $\lambda$ and using the common-mass bound proves
\begin{equation}
 \mathcal W\leq2-2(1-D_M)\sum_\lambda h(\lambda)
 \leq2-4(1-D_P)(1-D_M).
 \label{eq:222-classical-bound-proof}
\end{equation}

The same proof applies to probability measures on an arbitrary measurable ontic space. With $\nu=\mu_1+\mu_2$, let $m_x=d\mu_x/d\nu$ and $h=\min\{m_1,m_2\}$. Integrating Eq.~\eqref{eq:222-pointwise-bound} with $\mu_x(\lambda)$ replaced by $m_x(\lambda)$ gives Eq.~\eqref{eq:222-classical-bound-proof}, since $\int h\,d\nu=2(1-D_P^\Lambda)$.

Taking the two bounds in Eq.~\eqref{eq:222-classical-bound-proof} to be the actual ontological distinguishabilities gives $(1-D_P^\Lambda)(1-D_M^\Lambda)\leq (2-\mathcal W)/4$. The smaller of the two nonnegative factors is at most the square root of their product. Thus, for $0\leq\delta\leq2$,
\begin{equation}
 \mathcal W\geq2-\delta
 \quad\Longrightarrow\quad
 \max\{D_P^\Lambda,D_M^\Lambda\}\geq1-\frac{\sqrt{\delta}}{2}.
 \label{eq:near-perfect-ontological-alternative}
\end{equation}
At $\mathcal W=2$, either the preparation measures are mutually singular or their common part has positive mass. In the latter case the two certain outcomes force $e=1$ and $f=0$ almost everywhere on that common part.
\subsection{Ontological model that attains the bound of Theorem 1}
\label{app: thm1_model}
The following model attains the upper bound in Eq.~\eqref{eq:222-classical-bound}. For $D_P,D_M\in[1/2,1]$, consider three ontic states $\Lambda=\{\lambda_1,\lambda_2,\lambda_3\}$ with preparations and outcome-$1$ response probabilities
\begin{equation}
\begin{array}{c|ccc}
 &\lambda_1&\lambda_2&\lambda_3\\ \hline
 \mu_1&2(1-D_P)&2D_P-1&0\\
 \mu_2&2(1-D_P)&0&2D_P-1\\ \hline
 e&2D_M-1&1&0\\
 f&0&2(1-D_M)&0
\end{array}
\label{eq:222-saturating-model}
\end{equation}
All entries lie in $[0,1]$, the preparation rows are normalized, and outcome-$2$ responses are $1-e$ and $1-f$. Direct substitution gives
\begin{equation}
 \mathcal W=\sum_{\lambda\in\{\lambda_1,\lambda_2,\lambda_3\}}\left(\mu_1(\lambda)e(\lambda)+\mu_2(\lambda)(1-f(\lambda))\right) =2-4(1-D_P)(1-D_M).
 \label{eq:222-saturating-calculation}
\end{equation}
The ontological distinguishabilities are exactly
\begin{equation}
 \frac12\sum_{\lambda\in\Lambda}\max\{\mu_1(\lambda),\mu_2(\lambda)\}=D_P,
 \qquad
 \frac12\left(1+\max_{\lambda\in\Lambda}|e(\lambda)-f(\lambda)|\right)=D_M.
 \label{eq:222-saturating-ontological-distinguishabilities}
\end{equation}

To verify attainment of the operational values as well, allow the two preparations and two measurements in Eq.~\eqref{eq:222-saturating-model}, together with their classical mixtures and classical outcome processing. The table gives
\begin{equation}
  p(1|1,1)-p(1|2,1)=2D_P-1,
  \qquad p(1|1,1)-p(1|1,2)=2D_M-1.
  \label{eq:222-saturating-operational-biases}
\end{equation}
The measurement $M_1$ therefore distinguishes the two preparations with success probability $D_P$, and the probe $P_1$ distinguishes the two measurements with success probability $D_M$. The corresponding ontological values in Eq.~\eqref{eq:222-saturating-ontological-distinguishabilities} upper-bound the success probabilities of all allowed tests and probes. The optimal probabilities for these operations are therefore $D_P^\Lambda=D_P$ and $D_M^\Lambda=D_M$, respectively.

Two underlying states also suffice. With $a=2D_P-1$ and $b=2D_M-1$, take the two preparation distributions and outcome-$1$ responses to be
\begin{equation}
\begin{aligned}
 \mu_1&=(1,0), & \mu_2&=(1-a,a),\\
 \xi_1&=(1,0), & \xi_2&=(1-b,0).
\end{aligned}
\label{eq:letter-classical-attainer}
\end{equation}
The test $M_1$ and the probe $P_1$ attain the underlying discrimination probabilities $(1+a)/2=D_P$ and $(1+b)/2=D_M$, respectively. The witness takes the value $2-(1-a)(1-b)=2-4(1-D_P)(1-D_M)$.

\subsection{Models preserving each Pauli discrimination limit separately}
\label{app:separate-bod-models}
Consider the two preparations and two measurements of Eq.~\eqref{eq:letter-single-qubit-realization}. Equation~\eqref{eq:letter-pauli-table} gives their four outcome-$1$ probabilities. Spekkens' toy bit has four underlying states, and its elementary probes are uniform on two-element subsets of those states~\cite{Spekkens2007toy}. The preparation distributions and outcome-$1$ response functions
\begin{equation}
\begin{array}{c|cccc}
 &\lambda_1&\lambda_2&\lambda_3&\lambda_4\\ \hline
 \mu_1&1/2&1/2&0&0\\
 \mu_2&1/2&0&1/2&0\\ \hline
 e&1&1&0&0\\
 f&0&1&0&1
\end{array}
\label{eq:four-state-toy-table}
\end{equation}
reproduce all four probabilities. The shared mass at $\lambda_1$ is $1/2$, so $D_P^\Lambda=3/4$, and $M_1$ attains this probability for preparation discrimination. At $\lambda_1$ the two responses are opposite, giving $D_M^\Lambda=1$. The difference $e-f$ takes the values $(1,0,0,-1)$. Averaging this difference over a uniformly prepared pair gives an absolute value at most $1/2$, and the same bound holds for mixtures of these probes. The preparation $\mu_1$ attains it. The optimal single-system tests of the toy bit therefore distinguish each pair with probability $3/4$ in Eqs.~\eqref{op_dp} and~\eqref{op_dm}.

For a model preserving the measurement limit, use two underlying states and let preparation $P_x$ assign unit probability to $\lambda_x$. Choose $e(\lambda_1)=1$, $f(\lambda_1)=1/2$, $e(\lambda_2)=1/2$, and $f(\lambda_2)=0$. These responses reproduce the four probabilities. The disjoint preparation distributions give $D_P^\Lambda=1$, while $|e-f|=1/2$ at both underlying states gives $D_M^\Lambda=3/4$.

\section{Stabilizer procedures and preparation discrimination}
\label{app:single-qubit-stabilizer-povms}
\label{app:stabilizer-preparation-discrimination}
We use the standard Pauli and stabilizer formalism~\cite{gottesman1997stabilizer, PhysRevA.57.127,calderbank1998quantum,DehaeneDeMoor2003}. For $n$ qubits, the Pauli group and its Hermitian subset are
\begin{equation}
 \mathcal P_n:=\{i^\ell P_1\otimes\cdots\otimes P_n:
 \ell\in\{0,1,2,3\},\ P_j\in\{I,X,Y,Z\}\},
 \qquad \mathcal P_n^{\mathrm H}:=\{P\in\mathcal P_n:P=P^\dagger\}.
 \label{eq:stabilizer-pauli-group-definition}
\end{equation}
A pure-state stabilizer group $S$ is an Abelian subgroup of $\mathcal P_n$ of cardinality $2^n$ that excludes $-I$. Its $n$ independent generators have a one-dimensional common $+1$ eigenspace. For a normalized vector $\ket\chi$ in that space, write $S_\chi=S$ and identify physically equal pure states up to a global phase. The set $\mathrm{STAB}_n$ is the convex hull of their density operators. For zero qubits, $\mathrm{STAB}_0$ consists of the scalar state $1$. A Clifford unitary $U$ satisfies $U\mathcal P_nU^\dagger=\mathcal P_n$. The identity $I$ always acts on the system of the accompanying Pauli operator. The projective measurement of a Hermitian Pauli $P$ has effects
\begin{equation}
 \Pi_s^P:=\frac12(I+sP),\qquad s\in\{+1,-1\}.
 \label{eq:stabilizer-pauli-projectors}
\end{equation}
For the relation between Spekkens' toy theory and stabilizer quantum mechanics, including their equivalence in odd dimensions, see Ref.~\cite{catani2017spekkens}. Here the allowed operations specify discrimination tests. No noncontextuality assumption is imposed on their ontological models.

For a pure $m$-qubit stabilizer state $\ket\eta$, choose independent generators $G_1,\ldots,G_m$ of $S_\eta$. The projector is~\cite{gottesman1997stabilizer,PhysRevA.70.052328}
\begin{equation}
 \ket{\eta}\bra{\eta}
 =\prod_{j=1}^m\frac{I+G_j}{2}
 =2^{-m}\sum_{G\in S_\eta}G.
 \label{eq:stabilizer-projector-expansion}
\end{equation}
For any Hermitian Pauli $P\in\mathcal P_m^{\mathrm H}$, orthogonality of Pauli operators under the trace inner product therefore gives
\begin{equation}
 \bra{\eta}P\ket{\eta}=
 \begin{cases}
  1,&P\in S_\eta,\\
 -1,&-P\in S_\eta,\\
  0,&P\notin S_\eta\text{ and }-P\notin S_\eta.
 \end{cases}
 \label{eq:stabilizer-pauli-expectation-values}
\end{equation}
Consequently,
\begin{equation}
 \left(\bra{\eta}\Pi_{+1}^P\ket{\eta},
       \bra{\eta}\Pi_{-1}^P\ket{\eta}\right)
 \in\left\{(1,0),(0,1),(1/2,1/2)\right\}.
 \label{eq:stabilizer-pauli-outcome-distributions}
\end{equation}

The allowed discrimination tests are finite stabilizer procedures, defined as follows.

\begin{smdefinition}[Finite stabilizer procedure]
\label{def:finite-stabilizer-discrimination-protocol}
A finite stabilizer procedure acts on a register containing a finite number of qubits. It consists of the following operations, with subsequent choices allowed to depend on earlier classical outcomes:
\begin{enumerate}[label=\textnormal{(\roman*)}]
\item append a state in $\mathrm{STAB}_r$ for any finite number $r$ of ancillary qubits.
\item apply a Clifford unitary to any subset of the available qubits.
\item measure a Hermitian Pauli operator $P$ on the current register, with unnormalized outcome-$s$ map $\rho\mapsto\Pi_s^P\rho\Pi_s^P$ for $s\in\{+1,-1\}$.
\item discard any subset of the available qubits.
\end{enumerate}
Classical randomization and processing of the observed outcomes are allowed. Each procedure has finite upper bounds on its number of operations and qubits, but no common bound is imposed on the class of procedures. The procedure's primitive random sources are independent of the unknown preparation or device label. Adaptive choices may depend on observed outcomes and those random values, but have no other access to the unknown label. Conditional on the complete classical history, including realized random choices, an appended ancillary state is uncorrelated with the current quantum register.

A procedure may retain quantum systems and a classical result from a finite outcome set. If only the classical result is retained, all branches, including any failure branches, are included in the resulting effective POVM. A state-discrimination protocol is such a procedure followed by a guess of the preparation label from the classical result. Any remaining quantum systems are ignored.
\end{smdefinition}

\subsection{Single-qubit POVMs implemented by finite stabilizer procedures}
\label{app:single-qubit-pauli-axis-reduction}

Simulation by randomized projective measurements has been studied for general POVMs~\cite{Oszmaniec2017projective}. Ref.~\cite{stratton2026quantum} derives the equal-prior single-qubit discrimination probability for fixed stabilizer circuits and compares it with adaptive circuits using one ancillary qubit. Discrimination of orthogonal stabilizer ensembles and optimization over adaptive Pauli decision trees are studied in Ref.~\cite{Kwon2026testing}. The lemma below gives a direct simulation of the entire effective POVM of any finite single-qubit stabilizer procedure. The number of ancillas and adaptive steps is arbitrary but finite, and the input qubit need not be a stabilizer state.
\begin{smlemma}[Effective single-qubit stabilizer measurements]
\label{lem:stabilizer-discrimination}
Every finite-outcome POVM on one qubit implemented by a finite stabilizer procedure in Definition~\ref{def:finite-stabilizer-discrimination-protocol} can be implemented by randomly choosing one of $X,Y,Z$ and classically processing its binary outcome. The simulation reproduces the full outcome distribution, including any failure outcome, for every input state. Consequently, for any finite ensemble $\mathcal E=\{q_x,\rho_x\}_{x=1}^{N}$ of single-qubit states, with $q_x\geq0$ and $\sum_xq_x=1$, the optimal minimum-error discrimination and state-exclusion probabilities over all finite stabilizer procedures are each attained by a single Pauli measurement with classical processing. In the exclusion task, the reported label must belong to $\{1,\ldots,N\}$, and success means that it differs from the preparation label.
\end{smlemma}

\begin{proof}
Let $\{E_j\}_{j\in J}$ be the effective POVM of a finite adaptive stabilizer protocol, where $J$ is its finite set of final classical outcomes. Retaining every outcome gives $\sum_jE_j=I$. We first express each effect as a nonnegative combination of projectors onto Pauli eigenstates. We then use completeness to choose probabilities for measuring $X$, $Y$, or $Z$ and a rule for reporting $j$ from the selected measurement and its outcome.

Introduce a reference qubit $R$ and apply the protocol to the qubit $Q$ in the Bell state $\ket{\Phi^+}_{RQ}=(\ket{00}+\ket{11})/\sqrt{2}$. For each $j$, let $\mathcal N_j$ be the completely positive map describing that outcome, including all ancillary preparations and adaptive operations. Its associated effect is characterized by $\Tr[\mathcal N_j(\rho)]=\Tr(E_j\rho)$ for every qubit state $\rho$. Let $\mathrm{id}_R$ denote the identity channel on the reference. After tracing out the protocol's final quantum systems, the unnormalized reference state obeys the maximally entangled state--effect identity~\cite{Watrous2018}:
\begin{equation}
\begin{aligned}
\tau_j
&:=\Tr_{\mathrm{out}}
  [(\mathrm{id}_R\otimes\mathcal N_j)
    (\ket{\Phi^+}\bra{\Phi^+})] \\
&=\frac12\sum_{u,v\in\{0,1\}}
  \ket{u}\bra{v}\,
  \Tr[\mathcal N_j(\ket{u}\bra{v})]
 =\frac12E_j^{\mathsf T}.
\end{aligned}
\label{eq:single-qubit-stabilizer-reference-effect}
\end{equation}
The transpose is taken in the computational basis.

Resolve every mixed stabilizer ancilla into a mixture of pure stabilizer states and retain the label of the chosen state. Retain all classical random choices and Pauli outcomes. Before discarding a subsystem, measure each of its qubits in the computational basis and retain the outcomes. At the end, do the same for every quantum system other than $R$. The protocol's control ignores the additional outcomes. Summing the refined branches associated with the original outcome $j$ therefore recovers $\tau_j$.

On every refined branch of nonzero probability, the conditional joint state is a pure stabilizer state, by the Pauli update rule~\cite{gottesman1997stabilizer,PhysRevA.70.052328}. Tensor products and Clifford unitaries preserve pure stabilizer states. For a Pauli measurement on a pure stabilizer state, an observable commuting with all stabilizer generators acts as a scalar on their one-dimensional common eigenspace, so the outcome is deterministic. Otherwise, choose a generator that anticommutes with the observable and multiply the other anticommuting generators by it. The remaining generators then commute with the observable. Replacing the chosen generator by the measured observable with its observed sign gives a full independent set of commuting stabilizer generators for the conditional state.

After the computational-basis measurements preceding a discard, the state factors into the measured basis state and a pure state of the remaining qubits. The signed $Z$ operators on the measured qubits can be included in an independent generating set for the joint stabilizer group. Multiplying the other generators by them removes all their action on the measured qubits, leaving a full set of independent stabilizer generators for the remaining pure state. This proves that discarding with the stated refinement also preserves the pure-stabilizer property on every nonzero branch.

Consequently, the final reference state on each nonzero refined branch is one of the six single-qubit Pauli eigenstates. Averaging over the branches associated with $j$ shows that $\tau_j$ is a nonnegative combination of these six states. Transposition permutes the six states, since $X^{\mathsf T}=X$, $Y^{\mathsf T}=-Y$, and $Z^{\mathsf T}=Z$. Thus Eq.~\eqref{eq:single-qubit-stabilizer-reference-effect} implies that
\begin{equation}
E_j=a_jI+\sum_{P\in\{X,Y,Z\}}r_{jP}P,
\qquad
a_j\geq\sum_{P\in\{X,Y,Z\}}|r_{jP}|.
\label{eq:single-qubit-stabilizer-effect-cone}
\end{equation}
Here $a_j=\Tr(E_j)/2$ and all $r_{jP}$ are real. To obtain the coefficient bound in Eq.~\eqref{eq:single-qubit-stabilizer-effect-cone}, write $E_j$ as a nonnegative combination of Pauli eigenstate projectors. Then for each axis the absolute difference of its two coefficients is at most their sum. Completeness gives
\begin{equation}
\sum_j a_j=1,
\qquad
\sum_jr_{jP}=0
\quad\text{for every }P\in\{X,Y,Z\}.
\label{eq:single-qubit-stabilizer-effect-completeness}
\end{equation}

To construct the simulation, divide the coefficient $a_j$ among the three Pauli axes, assigning at least $|r_{jP}|$ to each axis $P$. Equation~\eqref{eq:single-qubit-stabilizer-effect-cone} ensures that this is possible. Assign the remaining weight to $X$ and define
\begin{equation}
\begin{aligned}
\delta_j&:=a_j-\sum_{P\in\{X,Y,Z\}}|r_{jP}|,\\
t_{jX}&:=|r_{jX}|+\delta_j,\qquad
t_{jY}:=|r_{jY}|,\qquad t_{jZ}:=|r_{jZ}|,\\
w_P&:=\sum_jt_{jP}.
\end{aligned}
\label{eq:single-qubit-stabilizer-simulation-weights}
\end{equation}
They satisfy $t_{jP}\geq|r_{jP}|$, $\sum_Pt_{jP}=a_j$, and $\sum_Pw_P=1$. Choose the Pauli observable $P$ with probability $w_P$. After observing $s\in\{+1,-1\}$, report $j$ with probability
\begin{equation}
p(j|P,s):=\frac{t_{jP}+s\,r_{jP}}{w_P},
\qquad w_P>0.
\label{eq:single-qubit-stabilizer-simulation-postprocessing}
\end{equation}
These probabilities are nonnegative and sum to one by Eq.~\eqref{eq:single-qubit-stabilizer-effect-completeness}. If $w_P=0$, that observable is never selected and $t_{jP}=r_{jP}=0$ for every $j$. The effect of the simulated outcome $j$ is
\begin{equation}
\begin{aligned}
\sum_{P:\,w_P>0}\sum_{s=\pm1}
w_Pp(j|P,s)\frac{I+sP}{2}
&=\sum_P(t_{jP}I+r_{jP}P)\\
&=a_jI+\sum_Pr_{jP}P=E_j.
\end{aligned}
\label{eq:single-qubit-stabilizer-full-povm-simulation}
\end{equation}
This reproduces the entire POVM with one randomized Pauli measurement and classical post-processing.

For minimum-error discrimination, the reported label is a guess of the prepared state. For state exclusion, the reported label must belong to $\{1,\ldots,N\}$, and success means that it differs from the prepared label. Both success probabilities are linear in the conditional outcome probabilities. The success probability of the randomized simulation is therefore an average of those of its Pauli branches and cannot exceed the optimum achievable by the best single Pauli measurement with classical post-processing. This proves both consequences.
\end{proof}

\subsection{Error lower bound for arbitrary finite adaptive stabilizer procedures}\label{app:errorlowerbound}

For $0<q<1$, it remains to show that every allowed protocol has error at least
\begin{equation}
 \min\{q,1-q\}|\langle\psi|\phi\rangle|^2.
 \label{eq:stabilizer-target-error-lower-bound}
\end{equation}
For each outcome history having positive probability under both hypotheses, we will multiply the squared overlap of the two conditional states by the smaller prior-weighted probability of that history. Clifford operations and appending the same pure ancilla preserve this contribution. We will show that a Pauli measurement cannot decrease the sum of these contributions over the possible histories. At termination, this sum is bounded above by the probability of an incorrect guess.

Fix a protocol $\mathsf P$ from Definition~\ref{def:finite-stabilizer-discrimination-protocol}, and let $P_{\mathrm{err}}(\mathsf P)$ denote its average probability of an incorrect guess. Every mixed stabilizer ancilla is a convex mixture of pure stabilizer states. Choose such a decomposition for each possible ancilla preparation. Sample all classical random choices, including these decomposition choices, in advance for every possible measurement history. This produces a random classical parameter $\nu$, independent of the unknown initial state. Conditional on $\nu$, each subsequent operation is a deterministic function of the preceding Pauli outcomes, and every appended ancilla is a pure stabilizer state. The Pauli outcomes remain random.

A discarded register can be retained, with all later operations acting trivially on it. This preserves every subsequent outcome probability and the final guess. We consequently have
\begin{equation}
 P_{\mathrm{err}}(\mathsf P)
 =\mathbb E_\nu P_{\mathrm{err}}(\mathsf Q_\nu),
 \label{eq:stabilizer-protocol-convex-reduction}
\end{equation}
where each $\mathsf Q_\nu$ uses pure stabilizer ancillas, Clifford unitaries, and Pauli measurements, with deterministic control that may depend on the observed outcomes and without discarding any register. It suffices to prove Eq.~\eqref{eq:stabilizer-target-error-lower-bound} for each $\mathsf Q_\nu$.

Fix one such protocol and write $\mathsf Q=\mathsf Q_\nu$. Let $T$ bound the number of Pauli measurements. Branches that terminate earlier can be padded with measurements of $I$, which leave the state unchanged and have a deterministic outcome. Let $\Omega_t$ be the set of measurement-outcome sequences after $t$ measurements. For $\omega\in\Omega_t$, define the prior-weighted branch probabilities
\begin{equation}
 a_\omega:=q\Pr[\omega\mid\psi],
 \qquad
 b_\omega:=(1-q)\Pr[\omega\mid\phi].
 \label{eq:stabilizer-branch-weights}
\end{equation}
If $a_\omega b_\omega>0$, denote the corresponding conditional states by $\ket{\alpha_\omega}$ and $\ket{\beta_\omega}$. Both are pure stabilizer states on the same registers. Indeed, the outcome sequence determines identical subsequent operations for the two initial states, and every nonzero Pauli projection of a pure stabilizer state is again a pure stabilizer state. The generator-update argument in the proof of Lemma~\ref{lem:stabilizer-discrimination} establishes this preservation under Pauli projection.

Define the auxiliary quantity
\begin{equation}
 F_t:=
 \sum_{\substack{\omega\in\Omega_t:\\a_\omega b_\omega>0}}
 \min\{a_\omega,b_\omega\}
 |\langle\alpha_\omega|\beta_\omega\rangle|^2.
 \label{eq:stabilizer-overlap-functional}
\end{equation}
At the beginning of the protocol,
\begin{equation}
 F_0=\min\{q,1-q\}|\langle\psi|\phi\rangle|^2.
 \label{eq:stabilizer-overlap-functional-initial}
\end{equation}
We will prove
\begin{equation}
 F_{t+1}\geqslant F_t,
 \qquad t=0,\ldots,T-1.
 \label{eq:stabilizer-overlap-functional-monotonicity}
\end{equation}

Consider one branch $\omega$ with $a_\omega b_\omega>0$, and abbreviate
\begin{equation}
 a:=a_\omega,\qquad b:=b_\omega,
 \qquad\ket{\alpha}:=\ket{\alpha_\omega},
 \qquad\ket{\beta}:=\ket{\beta_\omega}.
 \label{eq:stabilizer-fixed-branch-notation}
\end{equation}
Appending the same pure ancilla and applying the same Clifford unitary preserve both branch probabilities and the squared overlap. We therefore take $\ket{\alpha},\ket{\beta}$ to be the states immediately before the next Pauli measurement. For its projectors $\Pi_s^P$, define
\begin{equation}
 u_s:=\bra{\alpha}\Pi_s^P\ket{\alpha},
 \qquad
 v_s:=\bra{\beta}\Pi_s^P\ket{\beta},
 \qquad
 x_s:=\bra{\alpha}\Pi_s^P\ket{\beta}.
 \label{eq:stabilizer-fixed-branch-measurement-data}
\end{equation}

By Eq.~\eqref{eq:stabilizer-pauli-outcome-distributions}, each of $(u_{+1},u_{-1})$ and $(v_{+1},v_{-1})$ belongs to $\{(1,0),(0,1),(1/2,1/2)\}$.

Let $\mathcal C:=\{s\in\{+1,-1\}:u_sv_s>0\}$ be the outcomes possible for both initial states on this branch. Cauchy--Schwarz gives
\begin{equation}
 |x_s|^2\leqslant u_sv_s.
 \label{eq:stabilizer-outcome-cross-term-bound}
\end{equation}
Thus $x_s=0$ for $s\notin\mathcal C$. If $\mathcal C$ is empty, completeness of the two projectors implies $\langle\alpha|\beta\rangle=x_{+1}+x_{-1}=0$, and the branch contributes zero to both sides of the desired inequality.

For $s\in\mathcal C$, the new branch probabilities are $au_s$ and $bv_s$, and the normalized conditional states have overlap $x_s/\sqrt{u_sv_s}$. The total contribution of the extensions of $\omega$ to $F_{t+1}$ is therefore
\begin{equation}
 \sum_{s\in\mathcal C}
 \frac{\min\{au_s,bv_s\}}{u_sv_s}|x_s|^2.
 \label{eq:stabilizer-postmeasurement-contribution}
\end{equation}
For every common outcome,
\begin{equation}
 \frac{\min\{au_s,bv_s\}}{u_sv_s}
 \geqslant|\mathcal C|\min\{a,b\}.
 \label{eq:stabilizer-local-coefficient-bound}
\end{equation}
If $|\mathcal C|=1$, this follows from
\begin{equation}
 \frac{\min\{au_s,bv_s\}}{u_sv_s}
 =\min\left\{\frac a{v_s},\frac b{u_s}\right\}
 \geqslant\min\{a,b\},
 \label{eq:stabilizer-single-common-outcome-bound}
\end{equation}
since $u_s,v_s\leqslant1$. If $|\mathcal C|=2$, both distributions in Eq.~\eqref{eq:stabilizer-pauli-outcome-distributions} have two nonzero entries, so $u_s=v_s=1/2$ for both outcomes. The left-hand side of Eq.~\eqref{eq:stabilizer-local-coefficient-bound} then equals $2\min\{a,b\}$.

Using Eq.~\eqref{eq:stabilizer-local-coefficient-bound} and Cauchy--Schwarz once more, we obtain the branchwise inequality
\begin{align}
 \sum_{s\in\mathcal C}
 \frac{\min\{au_s,bv_s\}}{u_sv_s}|x_s|^2
 &\geqslant
 \min\{a,b\}|\mathcal C|\sum_{s\in\mathcal C}|x_s|^2
 \nonumber\\
 &\geqslant
 \min\{a,b\}\left|\sum_{s\in\mathcal C}x_s\right|^2
 \nonumber\\
 &=\min\{a,b\}|\langle\alpha|\beta\rangle|^2.
 \label{eq:stabilizer-local-overlap-monotonicity}
\end{align}
Branches with $a_\omega b_\omega=0$ contribute zero, since every extension is also impossible for the same initial state. Summing the branchwise inequality over $\omega$ proves Eq.~\eqref{eq:stabilizer-overlap-functional-monotonicity}.

Finally, on a terminal branch $\omega$, either guess incurs an error contribution at least $\min\{a_\omega,b_\omega\}$. Since each squared overlap is at most one,
\begin{align}
 P_{\mathrm{err}}(\mathsf Q)
 &\geqslant\sum_{\omega\in\Omega_T}\min\{a_\omega,b_\omega\}
 \nonumber\\
 &\geqslant F_T\geqslant F_0
 =\min\{q,1-q\}|\langle\psi|\phi\rangle|^2.
 \label{eq:stabilizer-discrimination-error-lower-bound}
\end{align}
Taking the expectation in Eq.~\eqref{eq:stabilizer-protocol-convex-reduction} proves the same lower bound for $\mathsf P$. Together with the attaining strategy, this proves the theorem.

The optimal test for a pure pair therefore needs no adaptation. For mixed stabilizer states, adaptive procedures can improve discrimination: Appendix C of Ref.~\cite{stratton2026quantum} gives two mixed two-qubit stabilizer states that an adaptive stabilizer procedure distinguishes perfectly, whereas fixed Clifford circuits followed by computational-basis measurements have optimal success probability $3/4$.

\subsection{Stabilizer discrimination in the single-qubit Pauli realization}
\label{app:single-qubit-stabilizer-realization}
Consider the equiprobable preparations $\rho_1=\ket{0}\bra{0}$ and $\rho_2=\ket{+}\bra{+}$, with binary measurements $M_1=\{(I+Z)/2,(I-Z)/2\}$ and $M_2=\{(I-X)/2,(I+X)/2\}$. The $+1$ eigenstates $\ket{0}$ of $Z$ and $\ket{+}$ of $X$ give $p(1|1,1)=p(2|2,2)=1$, so $\mathcal W=2$. Lemma~\ref{lem:stabilizer-discrimination} reduces preparation discrimination over all finite stabilizer procedures to an optimization over the three Pauli axes. For equally likely states, the best post-processing of a Pauli outcome gives
\begin{equation}
 D_P^{\mathrm{STAB}}
 =\max_{P\in\{X,Y,Z\}}
 \left[\frac12+\frac14
 \left|\Tr[(\rho_1-\rho_2)P]\right|\right]
 =\frac34.
 \label{eq:single-qubit-stabilizer-preparation-check}
\end{equation}
For measurement discrimination without a retained reference, a stabilizer probe $\rho$ gives success probability $\frac12+\frac14|\Tr[\rho(X+Z)]|$. Each pure single-qubit stabilizer state is a Pauli eigenstate, for which $|\Tr[\rho(X+Z)]|\leq1$. Convexity gives the same bound for all $\rho\in\mathrm{STAB}_1$, and either $\rho=\rho_1$ or $\rho=\rho_2$ attains it. Thus
\begin{equation}
 D_M^{\mathrm{STAB}}
 =\max_{\rho\in\mathrm{STAB}_1}
 \left[\frac12+\frac14|\Tr[\rho(X+Z)]|\right]
 =\frac34.
 \label{eq:single-qubit-stabilizer-measurement-check}
\end{equation}
These calculations establish the stabilizer discrimination values in Eq.~\eqref{eq:letter-elementary-values}. Setting both bounds in Eq.~\eqref{eq:222-classical-bound} to their operational values $3/4$ gives $7/4$, so the observed $\mathcal W=2$ exceeds the bound for simultaneous preservation by $1/4$. Moreover, Eq.~\eqref{eq:letter-perfect-alternative} requires $D_P^\Lambda=1$ or $D_M^\Lambda=1$ in every ontological model of these correlations.

\section{Measurement discrimination with retained reference systems}
\label{app:assisted-measurement-discrimination}

Let $Q$ be the measured system and $M_y=\{M_y^1,M_y^2\}$ a binary POVM, where $M_y^z$ is its outcome-$z$ effect. For an operator $T$ on $Q$, the corresponding measurement channel is
\begin{equation}
 \mathcal M_y(T)=\sum_{z=1}^2\Tr(M_y^zT)\ket z\bra z_C.
 \label{eq:assisted-measurement-channel}
\end{equation}
The vectors $\ket1_C,\ket2_C$ form the orthonormal classical-outcome basis of the register $C$. The measured system is discarded by the channel and is not returned. The hidden label $y\in\{1,2\}$ is uniformly distributed and independent of the discriminator's probe choice and classical random variables.

Let $R$ be a reference system. The discriminator prepares a normalized joint density operator $\omega_{QR}$, passes $Q$ through the unknown channel once, retains $R$, and guesses $y$ using $C$ and $R$. The conditional, unnormalized reference states are
\begin{equation}
\begin{aligned}
 \tau_{y,z}
 &=\Tr_Q[(\sqrt{M_y^z}\otimes I_R)\omega_{QR}
                 (\sqrt{M_y^z}\otimes I_R)]\\
 &=\Tr_Q[(M_y^z\otimes I_R)\omega_{QR}],\qquad
 \sigma_y=\sum_{z=1}^2\ket z\bra z_C\otimes\tau_{y,z}.
\end{aligned}
\label{eq:assisted-reference-states}
\end{equation}
The first expression proves positivity. The second follows by cyclicity of the partial trace for operators acting only on $Q$ and shows that the reference state depends only on the POVM effect. If an effect $0\preceq G_z\preceq I_R$ represents guessing $y=1$ after observing $z$, the success probability is
\begin{equation}
 p_{\mathrm{succ}}
 =\frac12\sum_{z=1}^2
 \left\{\Tr(G_z\tau_{1,z})+
              \Tr[(I_R-G_z)\tau_{2,z}]\right\}.
 \label{eq:assisted-success-probability}
\end{equation}

Write $D_{M,\mathrm{ass}}^{\mathrm{STAB}}$ for the supremum over all finite integers $r\geq0$ and all strategies that prepare $\omega_{QR}\in\mathrm{STAB}_{n+r}$ and use the finite stabilizer procedures of Definition~\ref{def:finite-stabilizer-discrimination-protocol} before and after one call to the unknown channel, where $Q$ has $n$ qubits and $R$ has $r$ qubits. Every run ends with a guess, and all branches contribute to its success probability. The device's internal random choices are not accessible. After the call, the available systems are $C$ and the retained reference. The discriminator also retains its own classical history, but the measured system is not returned.

Let $h$ denote the classical history obtained before the device is used. Its probability is independent of $y$. Conditional on $h$, Eq.~\eqref{eq:assisted-success-probability} applies with a probe state and final measurement that may depend on $h$. Averaging over $h$ gives the overall success probability. The effect $G_z$ includes any subsequent ancillary preparations, adaptive stabilizer operations, and final guess.

Write $D_{M,\mathrm{ass}}^{\mathrm{Q}}$ for the corresponding supremum with arbitrary finite-dimensional quantum probes and quantum procedures. A one-dimensional reference recovers the unassisted experiment. We first show that, for anticommuting Pauli measurements, a retained stabilizer reference does not improve on the unassisted stabilizer optimum.

\begin{smproposition}[Anticommuting Pauli measurements with a retained stabilizer reference]
\label{prop:assisted-stabilizer-measurements}
Let $A,B\in\mathcal P_n^{\mathrm H}$ satisfy $AB=-BA$, and let
\begin{equation}
 M_1=\left\{\frac{I+A}{2},\frac{I-A}{2}\right\},\qquad
 M_2=\left\{\frac{I-B}{2},\frac{I+B}{2}\right\}.
 \label{eq:assisted-pauli-pair}
\end{equation}
For the one-use measurement channels in Eq.~\eqref{eq:assisted-measurement-channel}, the optima with and without a retained stabilizer reference satisfy
\begin{equation}
 D_{M,\mathrm{ass}}^{\mathrm{STAB}}(M_1,M_2)
 =D_M^{\mathrm{STAB}}(M_1,M_2)=\frac34.
 \label{eq:assisted-stabilizer-value}
\end{equation}
Here $D_M^{\mathrm{STAB}}$ is optimized over stabilizer probes without a retained reference. In the assisted optimization, the reference may contain arbitrarily many qubits and may be entangled with the measured system, and the final test may be any finite adaptive stabilizer procedure. The measured system is discarded in both cases.
\end{smproposition}
\begin{proof}
We first take $n=1$, $A=Z$, and $B=X$. Resolving a mixed stabilizer probe into pure stabilizer states and giving its mixture label to the discriminator can only increase the success probability. The label is independent of $y$. It therefore suffices to bound every pure probe $\ket\Omega_{QR}$, together with arbitrary allowed subsequent operations. This reduction also applies separately on each preprocessing history.

The reduced state of $Q$ is either a pure Pauli eigenstate or $I_Q/2$. Here is a direct verification of this single-qubit case of the bipartite stabilizer structure~\cite{Fattal2004entanglement}. Each of $\langle X_Q\rangle$, $\langle Y_Q\rangle$, and $\langle Z_Q\rangle$ belongs to $\{0,+1,-1\}$ by Eq.~\eqref{eq:stabilizer-pauli-expectation-values}. At most one is nonzero, since a nonzero value places the corresponding signed Pauli in the stabilizer group, and two distinct one-qubit Paulis anticommute. Thus either all three expectations vanish or one has absolute value one. These are exactly the two stated reduced states.

If the reduced state is pure, $\ket\Omega_{QR}$ factors as $\ket\alpha_Q\otimes\ket\beta_R$. The reference state after either measurement is $\ket\beta\bra\beta$ for every outcome of nonzero probability, so it carries no information about $y$ beyond the outcome $z$. The best success probability is consequently the classical outcome-discrimination probability
\begin{equation}
 \frac12\left(1+
 \left|\bra\alpha\frac{Z+X}{2}\ket\alpha\right|\right)
 \leq\frac34,
 \label{eq:assisted-product-probe-bound}
\end{equation}
because $\ket\alpha$ is a Pauli eigenstate.

Suppose instead that $\Tr_R\ket\Omega\bra\Omega=I_Q/2$. The eigenvectors associated with outcome $z$ are
\begin{equation}
 \ket{t_{1,1}}=\ket0,\quad \ket{t_{1,2}}=\ket1,\quad
 \ket{t_{2,1}}=\ket-,\quad \ket{t_{2,2}}=\ket+.
 \label{eq:assisted-eigenvector-labels}
\end{equation}
Every outcome has probability $1/2$ under either value of $y$. The normalized conditional reference state is
\begin{equation}
 \ket{\chi_{y,z}}_R
 =\sqrt2\,(\bra{t_{y,z}}_Q\otimes I_R)\ket\Omega_{QR}.
 \label{eq:assisted-conditional-pure-states}
\end{equation}
It is a pure stabilizer state: Pauli projection preserves a pure stabilizer state on every nonzero branch, and the projected joint state factors into $\ket{t_{y,z}}_Q$ and the reference vector in Eq.~\eqref{eq:assisted-conditional-pure-states}. Removing the measured one-qubit Pauli eigenstate preserves the pure-stabilizer property of the remaining factor, as in the proof of Lemma~\ref{lem:stabilizer-discrimination}. For each fixed $z$,
\begin{equation}
\begin{aligned}
 \langle\chi_{1,z}|\chi_{2,z}\rangle
 &=2\bra\Omega
       (\ket{t_{1,z}}\bra{t_{2,z}}\otimes I_R)\ket\Omega\\
 &=\langle t_{2,z}|t_{1,z}\rangle,
 \qquad
 |\langle\chi_{1,z}|\chi_{2,z}\rangle|^2=\frac12.
\end{aligned}
\label{eq:assisted-conditional-overlap}
\end{equation}
Since the outcome probabilities are identical, the conditional priors for $y$ remain $1/2,1/2$. Theorem~\ref{thm:exact-pure-stabilizer-discrimination} therefore bounds discrimination of the two reference states by $1-\tfrac12\cdot\tfrac12=3/4$, including all further finite adaptive stabilizer processing. Averaging over $z$, over pure-probe mixture labels, and over preprocessing histories proves the single-qubit upper bound.

For general $n$, an anticommuting pair of Hermitian Pauli operators can be mapped by a Clifford unitary to $Z$ and $X$ on the same qubit, with the identity on the other qubits~\cite{DehaeneDeMoor2003}. Choose such a unitary $U$, so that
\begin{equation}
 UAU^\dagger=Z_{Q_1}\otimes I_S,\qquad
 UBU^\dagger=X_{Q_1}\otimes I_S,
 \label{eq:assisted-logical-pauli-reduction}
\end{equation}
where $S$ consists of the other $n-1$ qubits. Applying $U$ to the probe preserves the class of stabilizer states. In these coordinates, the actual measurement channel measures $Q_1$ and discards $Q_1S$. Enlarge the discriminator's access by retaining $S$ together with $R$ for the final test. Tracing out $S$ from the enlarged final state recovers the actual experiment, so this enlargement cannot reduce the optimal success probability. The enlarged experiment is exactly the single-qubit problem already bounded, with reference $SR$. Its optimum is at most $3/4$.

Finally, choose a pure stabilizer $+1$ eigenstate of $A$, which exists by extending $A$ to a maximal commuting stabilizer group. Anticommutation gives $\langle B\rangle=0$. Outcome $1$ then has probabilities $1$ and $1/2$ under $M_1$ and $M_2$, respectively. Guessing $y=1$ on outcome $1$ and $y=2$ on outcome $2$ succeeds with probability $3/4$, without a reference. This proves both equalities in Eq.~\eqref{eq:assisted-stabilizer-value}.
\end{proof}

With arbitrary quantum probes and final measurements, a retained reference cannot improve discrimination between two binary measurement channels (see Appendix~I of Ref.~\cite{Tendick2023distancebased}). The proof below expresses this result in terms of the equal-prior success probability.

\begin{smproposition}[Binary measurement channels in full quantum theory]
\label{prop:assisted-quantum-binary}
Let $M_1=\{E,I-E\}$ and $M_2=\{F,I-F\}$ be equally likely binary POVMs on any finite-dimensional system. With unrestricted quantum probes and tests, one use of the corresponding measurement channel gives the same optimum with and without a retained reference:
\begin{equation}
 D_{M,\mathrm{ass}}^{\mathrm{Q}}(M_1,M_2)
 =D_M^{\mathrm{Q}}(M_1,M_2)
 =\frac12\left(1+\|E-F\|_\infty\right).
 \label{eq:assisted-full-quantum-value}
\end{equation}
Here $D_M^{\mathrm{Q}}$ is the optimum over arbitrary quantum probes without a retained reference. The measurement channel discards the measured system in both cases.
\end{smproposition}
\begin{proof}
Fix a normalized probe-reference state $\omega_{QR}$ and put $H=E-F$. The difference of the two resulting states in Eq.~\eqref{eq:assisted-reference-states} is
\begin{equation}
 \sigma_1-\sigma_2
 =(\ket1\bra1-\ket2\bra2)_C\otimes T_R,
 \qquad T_R:=\Tr_Q[(H\otimes I_R)\omega_{QR}].
 \label{eq:assisted-channel-difference}
\end{equation}
The operator $T_R$ is Hermitian by cyclicity of the partial trace. The equal-prior Helstrom bound~\cite{Helstrom1969,Watrous2018} gives
\begin{equation}
 \max_{\text{final quantum tests}}p_{\mathrm{succ}}
 =\frac12+\frac14\|\sigma_1-\sigma_2\|_1
 =\frac12+\frac12\|T_R\|_1.
 \label{eq:assisted-helstrom-normalization}
\end{equation}
For every Hermitian contraction $K_R$,
\begin{equation}
 \left|\Tr(K_RT_R)\right|
 =\left|\Tr[\omega_{QR}(H\otimes K_R)]\right|
 \leq\|H\otimes K_R\|_\infty
 \leq\|H\|_\infty.
 \label{eq:assisted-trace-norm-duality}
\end{equation}
Trace-norm duality for Hermitian operators~\cite{Watrous2018} gives $\|T_R\|_1=\sup_{K_R=K_R^\dagger,\,\|K_R\|_\infty\leq1}|\Tr(K_RT_R)|$. Taking this supremum proves $\|T_R\|_1\leq\|H\|_\infty$. An eigenstate of $H$ associated with an eigenvalue of largest absolute value attains equality without a reference, with the two guesses interchanged if that eigenvalue is negative. Averaging over any preprocessing history cannot improve this bound. This proves Eq.~\eqref{eq:assisted-full-quantum-value}.
\end{proof}

Allowing a retained quantum reference in measurement discrimination therefore leaves the constraints in Theorem~\ref{thm:general-composition-law} unchanged. The maximum of $\mathcal W$ and the qubit constructions attaining it are consequently the same with and without a reference. For the anticommuting Pauli measurements in Eq.~\eqref{eq:assisted-pauli-pair}, $(A+B)^2=2I$ gives an optimal measurement-discrimination probability of $(1+1/\sqrt2)/2$ when arbitrary quantum probes and final measurements are allowed. Proposition~\ref{prop:assisted-stabilizer-measurements} gives the smaller optimum $3/4$ when probes and tests are restricted to stabilizer procedures. Both discrimination optima are attained without a reference.

Returning the measured system changes the access model and can increase the discrimination probability~\cite{PhysRevA.111.022221}. For example, a projective L\"uders instrument associates outcome projector $\Pi$ with the unnormalized state $\Pi\rho\Pi$. Apply the $Z$ or oppositely labeled $X$ instrument to one half of $\ket{\Phi^+}$ and retain both qubits. Conditional on outcome $1$, the two possible states are $\ket{00}$ and $\ket{--}$. Conditional on outcome $2$, they are $\ket{11}$ and $\ket{++}$. Each pair has squared overlap $1/4$, and each outcome has probability $1/2$ under either device, so the conditional priors remain equal. Theorem~\ref{thm:exact-pure-stabilizer-discrimination} then gives a stabilizer discrimination strategy with success $7/8$. This exceeds the $3/4$ optimum for the measurement channels because the strategy uses the returned measured qubit as well as the reference. Equation~\eqref{eq:assisted-measurement-channel} defines a different experiment, in which the measured qubit is discarded.

\section{Maximum witness values for a single stabilizer qubit}
\label{app:stabilizer-separations}
\label{app:universal-operational-bound}
We first prove the universal operational bound in Eq.~\eqref{eq:letter-universal-operational-bound}. It limits the additive excess of $\mathcal W$ over the bound in Eq.~\eqref{eq:222-classical-bound} evaluated at the actual operational discrimination probabilities to $1/4$. We also characterize equality in Eq.~\eqref{eq:universal-222-gap-bound}. The argument applies whenever the selected measurements and preparations are allowed in the corresponding discrimination tasks. We then determine the exact single-qubit stabilizer maximum under prescribed discrimination upper bounds and prove Theorem~\ref{thm:stabilizer-pair-activation} for every distinct nonorthogonal pure stabilizer pair.

\begin{proof}[Proof of Eqs.~\eqref{eq:letter-universal-operational-bound} and~\eqref{eq:universal-222-gap-bound}]
Using $M_1$ to distinguish the two equally likely preparations succeeds with probability
\begin{equation}
 \frac12\left[1+
 |p(1|1,1)-p(1|2,1)|\right].
 \label{eq:universal-gap-fixed-preparation-test}
\end{equation}
The operational optimum is at least this value, so
\begin{equation}
 |p(1|1,1)-p(1|2,1)|\leqslant2D_P^O-1.
 \label{eq:universal-gap-preparation-bias}
\end{equation}
Similarly, using $P_2$ as a probe for the two equally likely measurements gives
\begin{equation}
 |p(1|2,1)-p(1|2,2)|\leqslant2D_M^O-1.
 \label{eq:universal-gap-measurement-bias}
\end{equation}
Since $p(2|2,2)=1-p(1|2,2)$, the triangle inequality yields
\begin{align}
 \mathcal W-1
 &=p(1|1,1)-p(1|2,2)
 \nonumber\\
 &\leqslant|p(1|1,1)-p(1|2,1)|
       +|p(1|2,1)-p(1|2,2)|
 \nonumber\\
 &\leqslant2D_P^O+2D_M^O-2.
 \label{eq:universal-operational-witness-bound}
\end{align}
Equation~\eqref{eq:universal-operational-witness-bound} and the algebraic bound $\mathcal W\leq2$ give
\begin{equation}
 \mathcal W\leqslant\min\{2,2D_P^O+2D_M^O-1\}.
 \label{eq:universal-operational-witness-minimum}
\end{equation}
Both distinguishabilities lie in $[1/2,1]$. If $D_P^O+D_M^O\leqslant3/2$, then
\begin{align}
 \mathcal W-\left[2-4(1-D_P^O)(1-D_M^O)\right]
 &\leqslant(2D_P^O-1)(2D_M^O-1)
 \nonumber\\
 &\leqslant(D_P^O+D_M^O-1)^2
 \leqslant\frac14.
 \label{eq:universal-gap-first-region}
\end{align}
The middle inequality follows from the arithmetic--geometric mean inequality for the nonnegative numbers $2D_P^O-1$ and $2D_M^O-1$. If $D_P^O+D_M^O\geqslant3/2$, then
\begin{align}
 \mathcal W-\left[2-4(1-D_P^O)(1-D_M^O)\right]
 &\leqslant4(1-D_P^O)(1-D_M^O)
 \nonumber\\
 &\leqslant(2-D_P^O-D_M^O)^2
 \leqslant\frac14.
 \label{eq:universal-gap-second-region}
\end{align}
In the first region, equality throughout requires
\begin{equation}
 D_P^O=D_M^O,
 \qquad D_P^O+D_M^O=\frac32,
 \qquad\mathcal W=2D_P^O+2D_M^O-1.
 \label{eq:universal-gap-first-equality}
\end{equation}
In the second region, equality requires
\begin{equation}
 D_P^O=D_M^O,
 \qquad D_P^O+D_M^O=\frac32,
 \qquad\mathcal W=2.
 \label{eq:universal-gap-second-equality}
\end{equation}
In either region, equality forces $D_P^O=D_M^O=3/4$ and $\mathcal W=2$. These values also attain equality in Eq.~\eqref{eq:universal-222-gap-bound}.
\end{proof}
The single-qubit realization in Eq.~\eqref{eq:letter-single-qubit-realization}, with stabilizer discrimination as evaluated in Section~\ref{app:single-qubit-stabilizer-realization}, attains equality at $D_P=D_M=3/4$. Thus $1/4$ is the global maximum of this additive excess over operational theories and discrimination bounds.

\subsection{Exact single-qubit stabilizer maximum}
\label{app:single-qubit-stabilizer-maximum}

For prescribed $D_P,D_M\in[1/2,1]$, let $\mathcal W_{\mathrm{STAB}}^{\max}$ be the maximum of $\mathcal W$ over two single-qubit stabilizer mixtures and two binary measurements implemented by finite stabilizer procedures, subject to $D_P^{\mathrm{STAB}}\leq D_P$ and $D_M^{\mathrm{STAB}}\leq D_M$. Both discrimination probabilities are optimized over stabilizer procedures.

\begin{smthm}[Exact single-qubit stabilizer maximum]
\label{thm:single-qubit-stabilizer-maximum}
\label{thm:single-qubit-stabilizer-obstruction}
For $D_P,D_M\in[1/2,1]$, write $a=2D_P-1$, $b=2D_M-1$, and
\begin{equation}
 \begin{aligned}
 g(a,b)=\max\bigl\{&\tfrac12+b,\ a+(3-4a)b,\\
                  &a+(1-a)b\bigr\}.
 \end{aligned}
 \label{eq:letter-stabilizer-third-branch}
\end{equation}
Then
\begin{equation}
 \mathcal W_{\mathrm{STAB}}^{\max}=
 \begin{cases}
  1+a+b,&a,b\leq\tfrac12,\\
  1+b+2a(1-b),&a\leq\tfrac12\leq b,\\
  1+g(a,b),&b\leq\tfrac12\leq a,\\
  2,&a,b\geq\tfrac12.
 \end{cases}
 \label{eq:letter-stabilizer-maximum}
\end{equation}
Single-qubit stabilizer mixtures and Pauli measurements with classical randomization and outcome processing attain every branch. The maximum is unchanged when measurement discrimination allows a retained stabilizer reference, with the measured qubit discarded after one use.
\end{smthm}

The four cases distinguish whether each discrimination bound is below or above $3/4$. These are upper bounds, so an attaining realization need not have $D_P^{\mathrm{STAB}}=D_P$ and $D_M^{\mathrm{STAB}}=D_M$. The actual values are stated in Table~\ref{tab:stabilizer-maximum-attainers}. The asymmetry between $D_P$ and $D_M$ reflects the different state and effect constraints: preparation states have unit trace, whereas outcome processing allows measurement effects to mix Pauli projectors with $0$ or $I$, corresponding to sometimes reporting a fixed outcome.

\subsubsection{State and effect constraints}
\label{app:single-qubit-stabilizer-geometry}

To determine the single-qubit maximum $\mathcal W_{\mathrm{STAB}}^{\max}$ under the prescribed bounds $D_P,D_M$, we first characterize the allowed states and binary effects and express their discrimination probabilities in Pauli coordinates. We also prove that a retained stabilizer reference leaves the measurement optimum unchanged. The same optimization over states and effects therefore applies with or without a retained reference. The preparations belong to $\mathrm{STAB}_1$, and the measurements and discrimination procedures are those of Definition~\ref{def:finite-stabilizer-discrimination-protocol}.

Write $\boldsymbol\sigma=(X,Y,Z)$ and let $\mathbf u_x,\mathbf u_y,\mathbf u_z$ be the coordinate unit vectors in $\mathbb R^3$. For a real vector $v$, we use the vector norms
\begin{equation}
 \|v\|_{\ell^1}=\sum_{j\in\{x,y,z\}}|v_j|,
 \qquad
 \|v\|_{\ell^\infty}=\max_{j\in\{x,y,z\}}|v_j|.
 \label{eq:stabilizer-maximum-vector-norms}
\end{equation}
A single-qubit stabilizer mixture has the form
\begin{equation}
 \rho(r)=\frac12(I+r\cdot\boldsymbol\sigma),
 \qquad r\in\mathbb R^3,\qquad \|r\|_{\ell^1}\leq1.
 \label{eq:stabilizer-maximum-state-octahedron}
\end{equation}
Indeed, the six pure stabilizer states have Bloch vectors $\pm\mathbf u_x,\pm\mathbf u_y,\pm\mathbf u_z$, whose convex hull is the octahedron in Eq.~\eqref{eq:stabilizer-maximum-state-octahedron}.

Let $\mathcal E_{\mathrm{STAB}}$ be the set of outcome-$1$ effects of binary POVMs implementable by finite stabilizer procedures. Lemma~\ref{lem:stabilizer-discrimination} gives
\begin{equation}
 \mathcal E_{\mathrm{STAB}}
 =\operatorname{conv}\left\{0,I,
       \frac{I+P}{2},\frac{I-P}{2}:P\in\{X,Y,Z\}\right\}.
 \label{eq:stabilizer-maximum-effect-hull}
\end{equation}
In coefficient form this is
\begin{equation}
 E=\alpha I+e\cdot\boldsymbol\sigma\in\mathcal E_{\mathrm{STAB}}
 \quad\Longleftrightarrow\quad
 \|e\|_{\ell^1}\leq\min\{\alpha,1-\alpha\}.
 \label{eq:stabilizer-maximum-effect-coefficients}
\end{equation}
Necessity follows by applying the effect-cone inequality \eqref{eq:single-qubit-stabilizer-effect-cone} to both $E$ and $I-E$. For sufficiency, put $\ell=\|e\|_{\ell^1}$. The decomposition
\begin{equation}
 E=\sum_{j:e_j\ne0}2|e_j|
       \frac{I+\operatorname{sgn}(e_j)\sigma_j}{2}
       +(\alpha-\ell)I+(1-\alpha-\ell)0
 \label{eq:stabilizer-maximum-effect-decomposition}
\end{equation}
has nonnegative coefficients summing to one. Each projector is a Pauli effect, and $I$ and $0$ correspond to always reporting outcome $1$ and outcome $2$, respectively. Thus the decomposition is an allowed randomized binary measurement. This also proves the converse in Eq.~\eqref{eq:stabilizer-maximum-effect-hull}.

Take two preparations $\rho(r),\rho(s)$ and two outcome-$1$ effects
\begin{equation}
 E=\alpha I+e\cdot\boldsymbol\sigma,
 \qquad F=\beta I+f\cdot\boldsymbol\sigma,
 \qquad \delta=\alpha-\beta,\qquad d=e-f.
 \label{eq:stabilizer-maximum-device-coefficients}
\end{equation}
Measuring the Pauli $\sigma_j$ distinguishes the preparations with equal-prior success probability $1/2+|r_j-s_j|/4$. Lemma~\ref{lem:stabilizer-discrimination} proves that one of these three Pauli measurements is optimal among all finite stabilizer procedures. Therefore
\begin{equation}
 D_P^{\mathrm{STAB}}=\frac12+\frac14\|r-s\|_{\ell^\infty}.
 \label{eq:stabilizer-maximum-preparation-value}
\end{equation}
For a probe $\rho(u)$, the two outcome-$1$ probabilities differ by $\delta+d\cdot u$. Maximizing its absolute value over $\|u\|_{\ell^1}\leq1$ gives
\begin{equation}
 \max_{\|u\|_{\ell^1}\leq1}|\delta+d\cdot u|
 =|\delta|+\|d\|_{\ell^\infty},
 \qquad
 D_M^{\mathrm{STAB}}=\frac12+\frac12\left(|\delta|+\|d\|_{\ell^\infty}\right).
 \label{eq:stabilizer-maximum-measurement-value}
\end{equation}
The maximizing probe can be chosen to be a pure Pauli eigenstate.

\subsubsection{Measurement discrimination with a reference}

\begin{smproposition}[Binary single-qubit stabilizer measurements with a reference]
\label{prop:assisted-single-qubit-stabilizer-effects}
Let $M_1=\{E,I-E\}$ and $M_2=\{F,I-F\}$ be binary single-qubit POVMs with $E,F\in\mathcal E_{\mathrm{STAB}}$. For the one-use measurement channels of Eq.~\eqref{eq:assisted-measurement-channel},
\begin{equation}
 D_{M,\mathrm{ass}}^{\mathrm{STAB}}(M_1,M_2)
 =D_M^{\mathrm{STAB}}(M_1,M_2)
 =\frac12+\frac12\left(|\delta|+\|d\|_{\ell^\infty}\right).
 \label{eq:stabilizer-maximum-assisted-measurement-value}
\end{equation}
The reference may contain arbitrarily many qubits. Both its preparation and the final discrimination procedure may use the finite stabilizer operations of Definition~\ref{def:finite-stabilizer-discrimination-protocol}.
\end{smproposition}

\begin{proof}
The probe attaining Eq.~\eqref{eq:stabilizer-maximum-measurement-value} proves the lower bound. For the upper bound, condition on each classical history preceding the use of the unknown device. Its probability is independent of the device label. Resolve the conditional mixed stabilizer probe into pure stabilizer states and let the discriminator know the mixture label. Averaging the success probabilities of these more informative experiments bounds the original success probability. It suffices to consider a pure stabilizer probe $\ket\Omega_{QR}$, where $Q$ is the measured qubit.

As in the proof of Proposition~\ref{prop:assisted-stabilizer-measurements}, the reduced state of $Q$ is either a pure Pauli eigenstate or $I/2$. In the first case, the joint probe is a product state. The reference is then independent of the device label even after conditioning on the reported outcome, so the success probability is bounded by Eq.~\eqref{eq:stabilizer-maximum-measurement-value}.

In the second case, the bipartite stabilizer normal form gives Clifford unitaries $U_Q,U_R$ such that~\cite{Fattal2004entanglement}
\begin{equation}
 (U_Q\otimes U_R)\ket\Omega_{QR}
 =\ket{\Phi^+}_{QR_1}\otimes\ket\eta_{R'},
 \qquad R=R_1R',
 \label{eq:stabilizer-maximum-reference-normal-form}
\end{equation}
where $\ket\eta$ is a pure stabilizer state and $R_1$ is one qubit. In these coordinates the effects on $Q$ are $U_QEU_Q^\dagger$ and $U_QFU_Q^\dagger$. Conjugation by $U_Q$ permutes and changes signs of the Pauli coordinates, so it preserves $\delta$ and $\|d\|_{\ell^\infty}$. It also preserves $\mathcal E_{\mathrm{STAB}}$. We may consequently perform the calculation for the Bell probe with effects $E,F$ and put $K=E-F=\delta I+d\cdot\boldsymbol\sigma$.

The maximally entangled state--effect identity gives the differences of the unnormalized conditional reference states~\cite{Watrous2018}:
\begin{equation}
 \tau_{1,1}-\tau_{2,1}=\frac12K^{\mathsf T},
 \qquad
 \tau_{1,2}-\tau_{2,2}=-\frac12K^{\mathsf T}.
 \label{eq:stabilizer-maximum-bell-differences}
\end{equation}
The factor $\ket\eta\bra\eta$ is absorbed into the ancillary preparation of the final stabilizer procedure. Thus, after each outcome $z$, the effect $G_z$ for guessing the first device belongs to $\mathcal E_{\mathrm{STAB}}$ by Lemma~\ref{lem:stabilizer-discrimination}. Substitution into Eq.~\eqref{eq:assisted-success-probability} yields
\begin{equation}
 p_{\mathrm{succ}}
 =\frac12+\frac14
   \left[\Tr(G_1K^{\mathsf T})-\Tr(G_2K^{\mathsf T})\right].
 \label{eq:stabilizer-maximum-bell-success}
\end{equation}
Transposition permutes the six Pauli projectors and preserves $\mathcal E_{\mathrm{STAB}}$. By Eq.~\eqref{eq:stabilizer-maximum-effect-hull}, the maximum and minimum of $\Tr(GK)$ over this set occur among the values
\begin{equation}
 0,\quad 2\delta,\quad
 \delta\pm d_x,\quad\delta\pm d_y,\quad\delta\pm d_z.
 \label{eq:stabilizer-maximum-effect-pairings}
\end{equation}
These values are symmetric about $\delta$, and their largest distance from $\delta$ is $\max\{|\delta|,\|d\|_{\ell^\infty}\}$. Hence
\begin{equation}
 \max_{G_1,G_2\in\mathcal E_{\mathrm{STAB}}}p_{\mathrm{succ}}
 =\frac12+\frac12\max\{|\delta|,\|d\|_{\ell^\infty}\}
 \leq\frac12+\frac12\left(|\delta|+\|d\|_{\ell^\infty}\right).
 \label{eq:stabilizer-maximum-bell-bound}
\end{equation}
Equation~\eqref{eq:stabilizer-maximum-bell-bound} bounds the success probability for an entangled pure probe, while a product probe obeys Eq.~\eqref{eq:stabilizer-maximum-measurement-value}. These estimates apply conditional on each history before the device is used. Averaging over the mixture labels and histories completes the proof.
\end{proof}

\subsubsection{Upper bounds}
\label{app:single-qubit-stabilizer-optimization}
\label{app:single-qubit-stabilizer-small-a}
\label{app:single-qubit-stabilizer-large-a}

We prove Theorem~\ref{thm:single-qubit-stabilizer-maximum} in two parts. For the upper bounds, the value of $a$ determines the argument. When $a\leq1/2$, we write both preparation Bloch vectors relative to a vector whose $\ell^1$ norm is at most $1-2a$. When $a>1/2$ and $b\leq1/2$, a linear functional on the feasible preparation pairs is maximized at one of three vertex types. When $a,b\geq1/2$, the algebraic bound suffices. After proving the upper bounds, we give state and effect families attaining every branch.

\begin{proof}[Upper bounds for Theorem~\ref{thm:single-qubit-stabilizer-maximum}]
Let $D_P,D_M\in[1/2,1]$ be the prescribed upper bounds, and set $a=2D_P-1$ and $b=2D_M-1$. Equations~\eqref{eq:stabilizer-maximum-preparation-value} and~\eqref{eq:stabilizer-maximum-measurement-value} show that the constraints are exactly
\begin{equation}
 \begin{gathered}
 \|r\|_{\ell^1},\|s\|_{\ell^1}\leq1,
 \qquad \|r-s\|_{\ell^\infty}\leq2a,\\
 \|e\|_{\ell^1}\leq\min\{\alpha,1-\alpha\},
 \qquad
 \|f\|_{\ell^1}\leq\min\{\beta,1-\beta\},\\
 |\delta|+\|e-f\|_{\ell^\infty}\leq b,
 \qquad \delta=\alpha-\beta.
 \end{gathered}
 \label{eq:stabilizer-maximum-constraints}
\end{equation}
The witness is
\begin{equation}
 \mathcal W
 =\Tr[E\rho(r)]+\Tr[(I-F)\rho(s)]
 =1+\delta+e\cdot r-f\cdot s.
 \label{eq:stabilizer-maximum-objective}
\end{equation}
Thus $\mathcal W_{\mathrm{STAB}}^{\max}$ is the maximum of the expression in Eq.~\eqref{eq:stabilizer-maximum-objective} over the variables satisfying Eq.~\eqref{eq:stabilizer-maximum-constraints}. The feasible set is compact and the objective is continuous, so the maximum is attained. Proposition~\ref{prop:assisted-single-qubit-stabilizer-effects} shows that the same constraints apply with retained-reference assistance for measurement discrimination.

We first prove the upper bounds for $0\leq a\leq1/2$. The universal bound \eqref{eq:universal-operational-witness-minimum} gives $\mathcal W\leq1+a+b$. A second bound follows from the geometry of the preparation octahedron. Put $t=2a\in[0,1]$. For each coordinate $j$, choose $c_j$ to be the point nearest zero in the closed interval
\begin{equation}
 I_j=[\max\{r_j,s_j\}-t,\ \min\{r_j,s_j\}+t].
 \label{eq:stabilizer-maximum-common-vector-interval}
\end{equation}
The interval is nonempty because $|r_j-s_j|\leq t$. This choice gives
\begin{equation}
 \|r-c\|_{\ell^\infty}\leq t,
 \qquad \|s-c\|_{\ell^\infty}\leq t,
 \qquad \|c\|_{\ell^1}\leq1-t.
 \label{eq:stabilizer-maximum-common-vector-bounds}
\end{equation}
To prove $\|c\|_{\ell^1}\leq1-t$ in Eq.~\eqref{eq:stabilizer-maximum-common-vector-bounds}, suppose first that $c_j>0$. Then $c_j=\max\{r_j,s_j\}-t$, and $|r_j-s_j|\leq t$ implies that both $r_j$ and $s_j$ are at least $c_j$. If $c_j<0$, the analogous argument gives $r_j,s_j\leq c_j<0$. Thus $|c_j|\leq\min\{|r_j|,|s_j|\}$ for every coordinate. If $c\ne0$, choose a coordinate $j$ with $c_j\ne0$. One of the two vectors, say $r$, then satisfies $|r_j|=|c_j|+t$. Consequently $\|r\|_{\ell^1}\geq\|c\|_{\ell^1}+t$, which proves the claim. For $c=0$, the inequality follows from $t\leq1$.

Substituting Eq.~\eqref{eq:stabilizer-maximum-common-vector-bounds} into the witness in Eq.~\eqref{eq:stabilizer-maximum-objective} gives
\begin{align}
 \mathcal W-1
 &=\delta+(e-f)\cdot c+e\cdot(r-c)-f\cdot(s-c)
 \nonumber\\
 &\leq\delta+(1-t)\|e-f\|_{\ell^\infty}
                +t(\|e\|_{\ell^1}+\|f\|_{\ell^1})
 \nonumber\\
 &\leq\delta+(1-t)\|e-f\|_{\ell^\infty}
                +t(1-\alpha+\beta)
 \nonumber\\
 &=t+(1-t)\left(\delta+\|e-f\|_{\ell^\infty}\right)
 \nonumber\\
 &\leq t+(1-t)b.
 \label{eq:stabilizer-maximum-common-vector-witness-bound}
\end{align}
The second inequality uses $\|e\|_{\ell^1}\leq1-\alpha$ and $\|f\|_{\ell^1}\leq\beta$. Taking the smaller of the upper bounds in Eqs.~\eqref{eq:universal-operational-witness-minimum} and~\eqref{eq:stabilizer-maximum-common-vector-witness-bound}, with $t=2a$, gives
\begin{equation}
 \mathcal W\leq
 \min\{1+a+b,\ 1+b+2a(1-b)\}
 =
 \begin{cases}
 1+a+b,&b\leq1/2,\\
 1+b+2a(1-b),&b\geq1/2.
 \end{cases}
 \label{eq:stabilizer-maximum-small-a-bound}
\end{equation}
The two upper bounds in Eq.~\eqref{eq:stabilizer-maximum-small-a-bound} differ by $[1+b+2a(1-b)]-(1+a+b)=a(1-2b)$, which changes sign at $b=1/2$ for $a>0$.

Next suppose $1/2<a\leq1$ and $0\leq b\leq1/2$. For fixed effects, Eq.~\eqref{eq:stabilizer-maximum-objective} is linear in the preparation pair. Consider its feasible polytope
\begin{equation}
 \mathcal Q_a=
 \left\{(r,s):\|r\|_{\ell^1},\|s\|_{\ell^1}\leq1,
                  \ |r_j-s_j|\leq2a\text{ for }j=x,y,z\right\}.
 \label{eq:stabilizer-maximum-state-pair-polytope}
\end{equation}
We describe its vertices for $1/2<a<1$. At most one of the constraints $r_j-s_j=\pm2a$ can be active at a feasible point: two active coordinates would imply
\begin{equation}
 2\geq\|r\|_{\ell^1}+\|s\|_{\ell^1}
 \geq\|r-s\|_{\ell^1}\geq4a>2.
 \label{eq:stabilizer-maximum-one-active-cut}
\end{equation}
Let $v$ be a vertex of $\mathcal Q_a$, and let $H$ be the smallest face of the product of the two preparation octahedra containing $v$. If $H$ had dimension at least two, its tangent space would contain a nonzero direction preserving the one possible active constraint $r_j-s_j=\pm2a$. Since $v$ is in the relative interior of $H$ and all other added constraints are strict, sufficiently small steps in both directions would stay in $\mathcal Q_a$. This contradicts extremality. Hence $H$ is a vertex or an edge of the product polytope.

The original vertices are pairs of signed coordinate unit vectors. Pairs with opposite vectors on the same axis violate the constraint. All other pairs remain feasible. An edge of the product polytope fixes one of its two vectors and varies the other along an octahedron edge. Such an edge joins two nonantipodal coordinate vertices. A new vertex arises where an edge from an excluded antipodal pair meets $r_j-s_j=\pm2a$. Thus, up to a common signed coordinate permutation and an exchange of the preparations, the complete list is
\begin{equation}
 \begin{array}{c|cc}
 &r&s\\ \hline
 \mathrm{(i)}&\mathbf u_z&\mathbf u_z\\
 \mathrm{(ii)}&\mathbf u_z&\mathbf u_x\\
 \mathrm{(iii)}&(2a-1)\mathbf u_z+2(1-a)\mathbf u_x&-\mathbf u_z.
 \end{array}
 \label{eq:stabilizer-maximum-state-pair-vertices}
\end{equation}
For example, the last pair lies on the edge from $(\mathbf u_z,-\mathbf u_z)$ to $(\mathbf u_x,-\mathbf u_z)$, at the point where $r_z-s_z=2a$.

The reductions used in this list preserve the optimization. A common signed coordinate permutation of $r,s,e,f$ preserves all norms, scalar products, and effect constraints. An exchange of $r$ and $s$ is accompanied by replacing $(E,F)$ with $(I-F,I-E)$. This gives
\begin{equation}
 (\alpha,\beta,e,f)\longmapsto
 (1-\beta,1-\alpha,-f,-e),
 \label{eq:stabilizer-maximum-exchange-symmetry}
\end{equation}
which preserves $\delta$, $e-f$, and the witness. It therefore suffices to bound the three pairs in Eq.~\eqref{eq:stabilizer-maximum-state-pair-vertices}.

For pair (i), $\mathcal W-1=\delta+e_z-f_z\leq b$. Pair (ii) has actual preparation distinguishability $3/4$, so Eq.~\eqref{eq:universal-operational-witness-minimum} gives $\mathcal W-1\leq1/2+b$. For pair (iii), fix any feasible effects and define the affine function
\begin{equation}
 L(a):=\mathcal W-1
 =\delta+(2a-1)e_z+2(1-a)e_x+f_z.
 \label{eq:stabilizer-maximum-third-vertex-value}
\end{equation}
At the endpoints, the universal and algebraic bounds give
\begin{equation}
 L(1/2)\leq\frac12+b,
 \qquad L(1)\leq1.
 \label{eq:stabilizer-maximum-interpolation-endpoints}
\end{equation}
At $a=2/3$, the coefficients satisfy
\begin{align}
 3L(2/3)
 &=(\delta-e_z+f_z)
       +2\left[(\alpha+e_z+e_x)+(f_z-\beta)\right]
 \nonumber\\
 &\leq b+2.
 \label{eq:stabilizer-maximum-interpolation-middle}
\end{align}
Indeed, $\delta-e_z+f_z\leq|\delta|+|e_z-f_z|\leq b$, $\alpha+e_z+e_x\leq\alpha+\|e\|_{\ell^1}\leq1$, and $f_z-\beta\leq\|f\|_{\ell^1}-\beta\leq0$. Since $L$ is affine for fixed effects, interpolation gives
\begin{equation}
 L(a)\leq
 \begin{cases}
 a+(3-4a)b,&1/2\leq a\leq2/3,\\
 a+(1-a)b,&2/3\leq a\leq1.
 \end{cases}
 \label{eq:stabilizer-maximum-interpolated-bound}
\end{equation}
The weights in the first interval are $4-6a$ and $6a-3$ at $a=1/2$ and $a=2/3$, respectively. In the second interval they are $3-3a$ and $3a-2$ at $a=2/3$ and $a=1$. Both bounds hold uniformly over the allowed effects.

The difference between the two affine expressions in Eq.~\eqref{eq:stabilizer-maximum-interpolated-bound} is $(2-3a)b$. Combining the three vertex classes consequently gives
\begin{equation}
 \mathcal W\leq
 1+\max\left\{\frac12+b,\ a+(3-4a)b,\ a+(1-a)b\right\}.
 \label{eq:stabilizer-maximum-large-a-bound}
\end{equation}
The case $a=1/2$ agrees with Eq.~\eqref{eq:stabilizer-maximum-small-a-bound}. At $a=1$, the right-hand side of Eq.~\eqref{eq:stabilizer-maximum-large-a-bound} is $2$, so the algebraic bound proves this endpoint directly.

For $a,b\geq1/2$, the algebraic bound $\mathcal W\leq2$ completes the upper bound in Eq.~\eqref{eq:letter-stabilizer-maximum}.
\end{proof}

\subsubsection{Attaining constructions}
\label{app:single-qubit-stabilizer-attainment}

\begin{proof}[Attainment in Theorem~\ref{thm:single-qubit-stabilizer-maximum}]
For all four branches, we choose
\begin{equation}
 \rho_1=\Pi_{+1}^Z,
 \qquad E=\Pi_{+1}^Z,
 \qquad \Tr(E\rho_1)=1.
 \label{eq:stabilizer-maximum-common-attainer}
\end{equation}
Define the second preparation
\begin{equation}
 R_a=
 \begin{cases}
 (1-2a)\Pi_{+1}^Z+2a\Pi_{+1}^X,&0\leq a\leq1/2,\\
 (2a-1)\Pi_{-1}^Z+2(1-a)\Pi_{+1}^X,&1/2\leq a\leq1,
 \end{cases}
 \label{eq:stabilizer-maximum-attaining-state-family}
\end{equation}
and the outcome-$1$ effects
\begin{equation}
 \begin{aligned}
 A_b&=(1-2b)\Pi_{+1}^Z+2b\Pi_{-1}^X,
 &&0\leq b\leq1/2,\\
 B_b&=2(1-b)\Pi_{-1}^X,
 &&1/2\leq b\leq1,\\
 C_b&=(1-b)\Pi_{+1}^Z,
 &&0\leq b\leq1/2.
 \end{aligned}
 \label{eq:stabilizer-maximum-attaining-effect-families}
\end{equation}
The coefficients in $R_a$ are nonnegative and sum to one. The effect $A_b$ is a convex mixture of two Pauli effects. The effects $B_b$ and $C_b$ are mixtures of a Pauli effect and the zero effect, so each defines an allowed binary POVM.

For each construction, let
\begin{equation}
 a_{\mathrm{act}}:=2D_P^{\mathrm{STAB}}-1,
 \qquad b_{\mathrm{act}}:=2D_M^{\mathrm{STAB}}-1.
 \label{eq:stabilizer-maximum-actual-biases}
\end{equation}
Equations~\eqref{eq:stabilizer-maximum-preparation-value} and~\eqref{eq:stabilizer-maximum-measurement-value} give the values in Table~\ref{tab:stabilizer-maximum-attainers}. In particular, $a_{\mathrm{act}}=a$ for $\rho_2=R_a$ and $a_{\mathrm{act}}=1/2$ for $\rho_2=\Pi_{+1}^X$. For $F=A_b$, the effect difference is $b(Z+X)$, so $b_{\mathrm{act}}=b$. For $F=B_b$, the difference $E-F$ has scalar coefficient $\delta=b-1/2$ and largest absolute Pauli coefficient $1/2$, again giving $b_{\mathrm{act}}=b$. For $F=C_b$, the scalar and largest absolute Pauli coefficients of $E-F$ are both $b/2$. Finally, $F=\Pi_{-1}^X$ gives $b_{\mathrm{act}}=1/2$.

\begin{table}[htbp]
\centering
\renewcommand{\arraystretch}{1.3}
\begin{tabular}{c c c c c c}
\hline\hline
Parameter range & $\rho_2$ & $F$ & $a_{\mathrm{act}}$ & $b_{\mathrm{act}}$ & $\mathcal W$\\
\hline
$a,b\leq1/2$ & $R_a$ & $A_b$ & $a$ & $b$ & $1+a+b$\\
$a\leq1/2,\ b\geq1/2$ & $R_a$ & $B_b$ & $a$ & $b$ & $1+b+2a(1-b)$\\
$a\geq1/2,\ b\leq1/2$ & $\Pi_{+1}^X$ & $A_b$ & $1/2$ & $b$ & $3/2+b$\\
$a\geq1/2,\ b\leq1/2$ & $R_a$ & $A_b$ & $a$ & $b$ & $1+a+(3-4a)b$\\
$a\geq1/2,\ b\leq1/2$ & $R_a$ & $C_b$ & $a$ & $b$ & $1+a+(1-a)b$\\
$a,b\geq1/2$ & $\Pi_{+1}^X$ & $\Pi_{-1}^X$ & $1/2$ & $1/2$ & $2$\\
\hline\hline
\end{tabular}
\caption{Preparations and effects attaining the branches of Eq.~\eqref{eq:letter-stabilizer-maximum}, with $\rho_1$ and $E$ fixed by Eq.~\eqref{eq:stabilizer-maximum-common-attainer}. For $a\geq1/2$ and $b\leq1/2$, choose the largest of the three witness values listed for that range. The actual discrimination biases obey $a_{\mathrm{act}}\leq a$ and $b_{\mathrm{act}}\leq b$ in every row.}
\label{tab:stabilizer-maximum-attainers}
\end{table}

For $a,b\leq1/2$, the first row of Table~\ref{tab:stabilizer-maximum-attainers} gives
\begin{equation}
 [p(1|x,y)]_{x,y}
 =\begin{pmatrix}1&1-b\\1-a&1-a-b\end{pmatrix}.
 \label{eq:stabilizer-maximum-attaining-table}
\end{equation}
Thus $\mathcal W=1+a+b$. The remaining witness values in Table~\ref{tab:stabilizer-maximum-attainers} follow by substituting its $\rho_2$ and $F$ into $\mathcal W=2-\Tr(F\rho_2)$ and evaluating the overlaps of the Pauli eigenstates. For $a\geq1/2$ and $b\leq1/2$, the three constructions attain each of the three candidates in Eq.~\eqref{eq:stabilizer-maximum-large-a-bound}. Choosing the largest one proves equality. The final row attains the algebraic maximum whenever both prescribed bounds are at least $3/4$. This proves Eq.~\eqref{eq:letter-stabilizer-maximum} for every $D_P,D_M\in[1/2,1]$.
\end{proof}

\subsubsection{Attainment of the universal operational bound}
\label{app:single-qubit-stabilizer-maximum-consequences}

For $D_P,D_M\in[1/2,3/4]$, the first row of Table~\ref{tab:stabilizer-maximum-attainers} has $D_P^{\mathrm{STAB}}=D_P$ and $D_M^{\mathrm{STAB}}=D_M$ and saturates the universal operational inequality in Eq.~\eqref{eq:universal-operational-witness-minimum}. Consequently
\begin{equation}
 \mathcal W_{\mathrm{STAB}}^{\max}
 =2D_P+2D_M-1,
 \qquad D_P,D_M\in[1/2,3/4].
 \label{eq:stabilizer-maximum-universal-saturation}
\end{equation}
This proves Theorem~\ref{thm:single-qubit-stabilizer-saturation}. Allowing stabilizer preparations and measurements on more qubits cannot increase this maximum in the stated rectangle. Subtracting the upper bound in Eq.~\eqref{eq:222-classical-bound} from Eq.~\eqref{eq:stabilizer-maximum-universal-saturation} gives
\begin{equation}
 \mathcal W_{\mathrm{STAB}}^{\max}
 -\left[2-4(1-D_P)(1-D_M)\right]
 =(2D_P-1)(2D_M-1)
 \label{eq:stabilizer-maximum-rectangle-excess}
\end{equation}
on the same rectangle. At each pair of prescribed bounds in this rectangle, Eq.~\eqref{eq:stabilizer-maximum-rectangle-excess} is the largest excess over Eq.~\eqref{eq:222-classical-bound} permitted by any operational theory. At $a=b=1/2$, the attaining devices reduce to $\rho_1=\ket0\bra0$, $\rho_2=\ket+\bra+$, $E=\Pi_{+1}^Z$, and $F=\Pi_{-1}^X$. Stabilizer discrimination gives $D_P^{\mathrm{STAB}}=D_M^{\mathrm{STAB}}=3/4$, so their witness value $\mathcal W=2$ exceeds the bound of $7/4$ by $1/4$. Equation~\eqref{eq:universal-222-gap-bound} proves that no operational theory can give a larger excess over this joint bound. Independently of the allowed discrimination procedures, $\mathcal W=2$ requires $D_P^\Lambda=1$ or $D_M^\Lambda=1$ in every ontological model of these correlations.

\subsection{Proof of Theorem~\ref{thm:stabilizer-pair-activation}: distinct nonorthogonal pure stabilizer states}
\label{app: proof of theorem 3}

Let $\ket\psi,\ket\phi$ be distinct nonorthogonal pure $n$-qubit stabilizer states. We first derive their possible overlaps \cite{PhysRevA.70.052328,Garcia2014geometry}, then construct the anticommuting Pauli measurements. Throughout this subsection, $\mathbb F_2$ denotes the field with two elements. If $G\in S_\psi$ and $-G\in S_\phi$, then
\begin{equation}
 \langle\psi|\phi\rangle
 =\bra{\psi}G\ket{\phi}
 =-\langle\psi|\phi\rangle.
 \label{eq:opposite-stabilizer-orthogonality}
\end{equation}
The states would therefore be orthogonal. By the assumed nonorthogonality, the two stabilizer groups contain no opposite signed pair. For Hermitian Pauli operators,
\begin{equation}
 \Tr(GH)=
 \begin{cases}
  2^n,&G=H,\\
 -2^n,&G=-H,\\
  0,&G\neq\pm H.
 \end{cases}
 \label{eq:stabilizer-pauli-hilbert-schmidt}
\end{equation}
The projector expansion in Eq.~\eqref{eq:stabilizer-projector-expansion} consequently gives
\begin{align}
 |\langle\psi|\phi\rangle|^2
 &=\Tr\left(\ket{\psi}\bra{\psi}\ket{\phi}\bra{\phi}\right)
 \nonumber\\
 &=2^{-2n}\sum_{\substack{G\in S_\psi\\H\in S_\phi}}\Tr(GH)
 \nonumber\\
 &=2^{-n}|S_\psi\cap S_\phi|.
 \label{eq:stabilizer-overlap-intersection}
\end{align}
Every element of a stabilizer group has order at most two, and $S_\psi$ is isomorphic to $\mathbb F_2^n$. Its subgroup $S_\psi\cap S_\phi$ therefore has cardinality $2^{n-k}$ for some $k\in\{0,\ldots,n\}$. If $k=0$, the stabilizer groups coincide and their unique joint $+1$ eigenstates define the same density operator. Since the two pure states are distinct, $k\neq0$. Thus
\begin{equation}
 |\langle\psi|\phi\rangle|^2=2^{-k},
 \qquad k\in\{1,\ldots,n\}.
 \label{inner productt}
\end{equation}

We next establish the existence of anticommuting stabilizers. The binary symplectic representation of Pauli commutation is standard~\cite{calderbank1998quantum,DehaeneDeMoor2003}. The Pauli group modulo its scalar phases is the binary symplectic vector space
\begin{equation}
 \overline{\mathcal P}_n
 :=\mathcal P_n/\{\pm I,\pm iI\}
 \cong\mathbb F_2^{2n}.
 \label{eq:stabilizer-binary-symplectic-space}
\end{equation}
Commutation is equivalent to a zero symplectic product of the binary representatives. Write $\overline S_\chi$ for the image of $S_\chi$ and $\overline S_\chi^\perp$ for its symplectic orthogonal complement. The image is an $n$-dimensional isotropic subspace. Nondegeneracy of the symplectic form gives dimension $n$ for the complement. Since it contains $\overline S_\chi$, the two are equal:
\begin{equation}
 \overline S_\chi^\perp=\overline S_\chi.
 \label{eq:stabilizer-lagrangian-property}
\end{equation}
Suppose every element of $S_\psi$ commuted with every element of $S_\phi$. Then
\begin{equation}
 \overline S_\phi\subseteq\overline S_\psi^\perp
 =\overline S_\psi.
 \label{eq:stabilizer-commuting-subspace-inclusion}
\end{equation}
The two subspaces have the same dimension and must be equal. For each Hermitian $H\in S_\phi$, there would therefore be $G\in S_\psi$ with $H=\pm G$. The negative sign is excluded by Eq.~\eqref{eq:opposite-stabilizer-orthogonality}. Thus $S_\phi=S_\psi$, contradicting the distinctness of the states. Some $A\in S_\psi$ and $B\in S_\phi$ must consequently satisfy $AB=-BA$.

For the measurements in Theorem~\ref{thm:stabilizer-pair-activation}, the defining stabilizer eigenvalues give
\begin{equation}
 \Tr\left(\ket{\psi}\bra{\psi}M_1^1\right)=1,
 \qquad
 \Tr\left(\ket{\phi}\bra{\phi}M_2^2\right)=1.
 \label{eq:stabilizer-pair-certain-outcomes}
\end{equation}
Therefore,
\begin{equation}
 \mathcal W=p(1|1,1)+p(2|2,2)=2.
 \label{eq:stabilizer-pair-algebraic-witness}
\end{equation}
For equally likely preparations, Theorem~\ref{thm:exact-pure-stabilizer-discrimination} gives
\begin{equation}
 D_P^{\mathrm{STAB}}
 =1-\frac12|\langle\psi|\phi\rangle|^2
 =1-2^{-(k+1)}.
 \label{eq:stabilizer-pair-preparation-distinguishability}
\end{equation}

Measurement distinguishability is defined here by an allowed probe state and the classical outcome of the unknown measurement, as in Eq.~\eqref{op_dm}. For two equiprobable binary measurements, the scalar identity $\max\{a,b\}+\max\{1-a,1-b\}=1+|a-b|$ gives
\begin{align}
 D_M^{\mathrm{STAB}}
 &=\max_{\rho\in\mathrm{STAB}_n}
 \frac12\sum_{z=1,2}\max_y\Tr(\rho M_y^z)
 \nonumber\\
 &=\frac12\left(1+
 \max_{\rho\in\mathrm{STAB}_n}
 \left|\Tr\left[\rho(M_1^1-M_2^1)\right]\right|\right).
 \label{eq:stabilizer-binary-measurement-distinguishability}
\end{align}
The effect difference is
\begin{equation}
 M_1^1-M_2^1=\frac{A+B}{2}.
 \label{eq:stabilizer-measurement-effect-difference}
\end{equation}
For a pure stabilizer state $\ket{\chi}$, each of $\bra{\chi}A\ket{\chi}$ and $\bra{\chi}B\ket{\chi}$ belongs to $\{0,+1,-1\}$ by Eq.~\eqref{eq:stabilizer-pauli-expectation-values}. Both cannot be nonzero: otherwise $S_\chi$ would contain signed copies of both $A$ and $B$, contradicting its commutativity. Thus $|\bra{\chi}(A+B)\ket{\chi}|\leqslant1$. Convexity extends this bound to every $\rho\in\mathrm{STAB}_n$.

The bound is attained by $\rho=\ket{\psi}\bra{\psi}$. Indeed, $\bra{\psi}A\ket{\psi}=1$, while anticommutation gives $\bra{\psi}B\ket{\psi}=\bra{\psi}ABA\ket{\psi}=-\bra{\psi}B\ket{\psi}=0$. Consequently,
\begin{equation}
 \max_{\rho\in\mathrm{STAB}_n}
 \left|\Tr\left[\rho(M_1^1-M_2^1)\right]\right|
 =\frac12,
 \qquad D_M^{\mathrm{STAB}}=\frac34.
 \label{eq:stabilizer-probe-expectation-bound}
\end{equation}
Setting the two prescribed bounds in Eq.~\eqref{eq:222-classical-bound} equal to these actual stabilizer discrimination probabilities gives the upper bound $2-2^{-(k+1)}$. The value $\mathcal W=2$ exceeds it by $2^{-(k+1)}$, proving Theorem~\ref{thm:stabilizer-pair-activation}. Proposition~\ref{prop:assisted-stabilizer-measurements} shows that the measurement value in Eq.~\eqref{eq:stabilizer-probe-expectation-bound}, and hence this excess, is unchanged by the retained-reference procedures defined in Section~\ref{app:assisted-measurement-discrimination}.

For every $n\geqslant1$, the choices
\begin{equation}
 \ket{\psi}=\ket{0}^{\otimes n},
 \qquad
 \ket{\phi}=\ket{+}\otimes\ket{0}^{\otimes(n-1)},
 \qquad
 A=Z\otimes I^{\otimes(n-1)},
 \qquad
 B=X\otimes I^{\otimes(n-1)}
 \label{eq:maximal-stabilizer-pair}
\end{equation}
have $k=1$ and $D_P^{\mathrm{STAB}}=D_M^{\mathrm{STAB}}=3/4$ under stabilizer discrimination. Their witness value is $2$, and the upper bound in Eq.~\eqref{eq:222-classical-bound} at these discrimination probabilities is $7/4$. They therefore attain the universal maximum excess $1/4$ established in Eq.~\eqref{eq:universal-222-gap-bound}.

\section{Proof of Theorem~\ref{thm:general-composition-law}: quantum maximum and additive excess}
\label{app:exact_quantum_maxima}

\subsection{Operational constraints and the operator estimate}

Let $\rho_1,\rho_2$ be density operators and $E,F$ measurement effects on a common finite-dimensional Hilbert space, with no restriction on its dimension. Preparation discrimination now allows arbitrary quantum measurements, and measurement discrimination allows arbitrary quantum probes and final measurements. The unknown measurement is used once and discards the measured system. Throughout this section, $D_P,D_M\in[1/2,1]$ are prescribed upper bounds on these operational discrimination probabilities. Write $M_1=\{E,I-E\}$ and $M_2=\{F,I-F\}$. Theorem~\ref{thm:general-composition-law} expresses the maximum in terms of the angles $\theta_P,\theta_M\in[0,\pi/2]$ defined by $\sin\theta_P=2D_P-1$ and $\sin\theta_M=2D_M-1$. In the operator estimates below, we write $a=\sin\theta_P$ and $b=\sin\theta_M$. The witness is
\begin{equation}
 \mathcal W=\Tr(\rho_1E)+\Tr[\rho_2(I-F)].
 \label{eq:general-composition-witness-operator-form}
\end{equation}
For a fixed probe state $\rho$ without a retained reference, the optimal success probability for distinguishing the two equiprobable measurements is
\begin{align}
 \frac12\sum_{z=1,2}\max_y\Tr(\rho M_y^z)
 &=\frac12\left[
 \max\{\Tr(\rho E),\Tr(\rho F)\}
 +\max\{1-\Tr(\rho E),1-\Tr(\rho F)\}
 \right]
 \nonumber\\
 &=\frac12\left[1+|\Tr[\rho(E-F)]|\right].
 \label{eq:general-composition-fixed-probe-distinguishability}
\end{align}
Optimizing over all probe states gives
\begin{equation}
 D_M^{\mathrm{Q}}
 =\max_\rho\frac12\sum_{z=1,2}\max_y\Tr(\rho M_y^z)
 =\frac12\left(1+\|E-F\|_\infty\right).
 \label{quantum measurement dist}
\end{equation}
Here we used $\max_\rho|\Tr(\rho A)|=\|A\|_\infty$ for a Hermitian operator $A$, which follows by choosing an eigenstate associated with an eigenvalue of largest absolute value. Proposition~\ref{prop:assisted-quantum-binary} proves that a retained quantum reference and a final quantum measurement do not increase this optimum. Thus, with or without a retained reference, the constraint $D_M^{\mathrm{Q}}\leq D_M$ is equivalent to
\begin{equation}
 \|E-F\|_\infty\leqslant \sin\theta_M=b.
 \label{eq:222-quantum-distinguishability-constraints}
\end{equation}
Similarly, the Helstrom bound~\cite{Helstrom1969,Watrous2018} gives $D_P^{\mathrm{Q}}=\frac12+\frac14\|\rho_1-\rho_2\|_1$, so the preparation constraint $D_P^{\mathrm{Q}}\leq D_P$ is equivalent to
\begin{equation}
 \frac12\|\rho_1-\rho_2\|_1\leqslant \sin\theta_P=a.
 \label{eq:222-quantum-distinguishability-constraints2}
\end{equation}

Maximizing $\mathcal W$ over all finite-dimensional quantum realizations subject to Eqs.~\eqref{eq:222-quantum-distinguishability-constraints} and~\eqref{eq:222-quantum-distinguishability-constraints2} gives $\mathcal W_Q^{\max}$ of Theorem~\ref{thm:general-composition-law}. The upper-bound proof uses $\mathsf D:=E-F$ and $\mathsf S:=E+F-I$. Effect positivity gives a factorization $\mathsf S=(I-\mathsf D)^{1/2}K(I-\mathsf D)^{1/2}$ with $K$ a Hermitian contraction, as proved in Eq.~\eqref{eq:general-composition-X-factorization}. We compare this expression with the one obtained by replacing $I-\mathsf D$ by $cI-\mathsf D$. The following lemma controls their difference without assuming that $\mathsf D$ and $K$ commute. It will reduce the witness bound to a minimization over $c$.

\begin{smlemma}[Operator estimate without a commutativity assumption]
\label{lem:general-composition-operator-interval}
For $0\leq b\leq c\leq1$, let $\mathsf D$ and $K$ be Hermitian operators on the same finite-dimensional Hilbert space, with $\|\mathsf D\|_\infty\leq b$ and $\|K\|_\infty\leq1$. Then
\begin{equation}
 \begin{aligned}
 &\left\|
 (I-\mathsf D)^{1/2}K(I-\mathsf D)^{1/2}
 -(cI-\mathsf D)^{1/2}K(cI-\mathsf D)^{1/2}
 \right\|_\infty
 \leqslant
 \sqrt{1-b^2}
 -\sqrt{c^2-b^2}.
 \end{aligned}
 \label{eq:general-composition-operator-interval-bound}
\end{equation}
\end{smlemma}

A single qubit attains equality in Eq.~\eqref{eq:general-composition-operator-interval-bound}. For $\mathsf D=bZ$ and $K=X$, the two terms inside the norm are $\sqrt{1-b^2}\,X$ and $\sqrt{c^2-b^2}\,X$, respectively.

\begin{proof}
If $b=0$, then $\mathsf D=0$ and the operator inside the norm is $(1-c)K$, so the conclusion follows from $\|K\|_\infty\leq1$. Assume henceforth that $0<b\leq c\leq1$. Let $T$ be the Hermitian operator inside the norm in Eq.~\eqref{eq:general-composition-operator-interval-bound}, and fix a unit vector $v$. Define
\begin{align}
 \alpha&:=(I-\mathsf D)^{1/2}v,\nonumber\\
 \beta&:=(cI-\mathsf D)^{1/2}v,\nonumber\\
 \ell&:=\sqrt{1-b^2}-\sqrt{c^2-b^2}.
 \label{eq:general-composition-lemma-vectors}
\end{align}
We first bound the quadratic form of $T$ on $v$. Trace-norm duality~\cite{Watrous2018} gives
\begin{align}
 |\langle v,Tv\rangle|
 &=\left|\Tr\left[K\bigl(
   |\alpha\rangle\langle\alpha|-|\beta\rangle\langle\beta|
   \bigr)\right]\right|\nonumber\\
 &\leq\bigl\||\alpha\rangle\langle\alpha|
          -|\beta\rangle\langle\beta|\bigr\|_1.
 \label{eq:general-composition-trace-duality}
\end{align}
The operator on the right has rank at most two. Its two eigenvalues, padded with zeros when necessary, have sum $\|\alpha\|^2-\|\beta\|^2$ and product $|\langle\alpha,\beta\rangle|^2-\|\alpha\|^2\|\beta\|^2\leq0$. They therefore have opposite signs unless one is zero. It follows that
\begin{equation}
 \bigl\||\alpha\rangle\langle\alpha|
       -|\beta\rangle\langle\beta|\bigr\|_1^2
 =\bigl(\|\alpha\|^2+\|\beta\|^2\bigr)^2
       -4|\langle\alpha,\beta\rangle|^2.
 \label{eq:general-composition-rank-one-trace-norm}
\end{equation}

The two square roots in Eq.~\eqref{eq:general-composition-lemma-vectors} are functions of the same Hermitian operator, even though neither need commute with $K$. Choose an orthonormal eigenbasis $\{u_j\}_{j=1}^m$ of $\mathsf D$, with eigenvalues $d_j\in[-b,b]$. Set $w_j:=|\langle u_j,v\rangle|^2$, so $w_j\geq0$ and $\sum_{j=1}^m w_j=1$. Define $f_c(y):=\sqrt{(1-y)(c-y)}$ for $y\in[-b,b]$ and set
\begin{align}
 \eta&:=\sum_{j=1}^m w_j\frac{b+d_j}{2b}\in[0,1],\nonumber\\
 u&:=\sum_{j=1}^m w_j f_c(d_j).
 \label{eq:general-composition-spectral-averages}
\end{align}
Then
\begin{equation}
 \sum_{j=1}^m w_jd_j=b(2\eta-1),
 \label{eq:general-composition-spectral-mean}
\end{equation}
and the spectral decomposition gives
\begin{equation}
 \langle\alpha,\beta\rangle
 =\sum_{j=1}^m w_j\sqrt{(1-d_j)(c-d_j)}=u.
 \label{eq:general-composition-vector-overlap}
\end{equation}
In particular, $u\geq0$. Since $\|\alpha\|^2+\|\beta\|^2=1+c-2\sum_{j=1}^m w_jd_j$, Eq.~\eqref{eq:general-composition-rank-one-trace-norm} becomes
\begin{equation}
 \bigl\||\alpha\rangle\langle\alpha|
       -|\beta\rangle\langle\beta|\bigr\|_1^2
 =[1+c+2b(1-2\eta)]^2-4u^2.
 \label{eq:general-composition-rank-one-spectral-form}
\end{equation}

It remains to bound $u$ from below. For $c<1$, differentiation gives $f_c''(y)=-(1-c)^2/[4((1-y)(c-y))^{3/2}]\leq0$ wherever the denominator is nonzero. By continuity, concavity also holds when $f_c$ vanishes at an endpoint. When $c=1$, $f_c(y)=1-y$ is affine. Thus $f_c$ lies above the line joining its endpoint values $f_c(-b)=\sqrt{(1+b)(c+b)}$ and $f_c(b)=\sqrt{(1-b)(c-b)}$:
\begin{equation}
 f_c(y)\geq\frac{b-y}{2b}f_c(-b)+\frac{b+y}{2b}f_c(b),
 \qquad -b\leq y\leq b.
 \label{eq:general-composition-pointwise-chord}
\end{equation}
Averaging over the eigenvalues with weights $w_j$ gives
\begin{equation}
 u\geq(1-\eta)f_c(-b)+\eta f_c(b).
 \label{eq:general-composition-chord-bound}
\end{equation}
Both sides are nonnegative. Substitution into Eq.~\eqref{eq:general-composition-rank-one-spectral-form} therefore yields
\begin{align}
 \bigl\||\alpha\rangle\langle\alpha|
       -|\beta\rangle\langle\beta|\bigr\|_1^2
 &\leq[1+c+2b(1-2\eta)]^2
       -4\bigl[(1-\eta)f_c(-b)+\eta f_c(b)\bigr]^2\nonumber\\
 &=(1-c)^2+4\eta(1-\eta)\bigl[\ell^2-(1-c)^2\bigr].
 \label{eq:general-composition-chord-calculation}
\end{align}
The final equality in Eq.~\eqref{eq:general-composition-chord-calculation} follows by expanding the squares and using
\begin{align}
 f_c(-b)^2+f_c(b)^2&=2(c+b^2),\nonumber\\
 f_c(-b)^2-f_c(b)^2&=2b(1+c),\nonumber\\
 f_c(-b)^2f_c(b)^2&=(1-b^2)(c^2-b^2).
 \label{eq:general-composition-endpoint-products}
\end{align}
Taking the nonnegative square root in the third line of Eq.~\eqref{eq:general-composition-endpoint-products} determines $f_c(-b)f_c(b)$ in the cross term of Eq.~\eqref{eq:general-composition-chord-calculation}.

Finally, rationalizing the differences gives
\begin{equation}
 \ell-(1-c)
 =\frac{b^2}{c+\sqrt{c^2-b^2}}
  -\frac{b^2}{1+\sqrt{1-b^2}}\geq0,
 \label{eq:general-composition-ell-bound}
\end{equation}
because $0<b\leq c\leq1$ ensures positive denominators and
\begin{equation}
 c+\sqrt{c^2-b^2}\leq1+\sqrt{1-b^2}.
 \label{eq:general-composition-denominator-order}
\end{equation}
Therefore $0\leq1-c\leq\ell$. Together with $4\eta(1-\eta)\leq1$, this bounds the right-hand side of Eq.~\eqref{eq:general-composition-chord-calculation} by $\ell^2$, so
\begin{equation}
 \bigl\||\alpha\rangle\langle\alpha|
       -|\beta\rangle\langle\beta|\bigr\|_1\leq\ell.
 \label{eq:general-composition-final-trace-bound}
\end{equation}
Equation~\eqref{eq:general-composition-trace-duality} now gives $|\langle v,Tv\rangle|\leq\ell$ for every unit vector $v$. Taking the supremum proves $\|T\|_\infty\leq\ell$, as required. The argument includes $c=b$ and $c=1$ and does not require invertibility or commutation with $K$.
\end{proof}

\subsection{Upper bound and attaining qubit strategies}\label{supp: qubit strategy}

We write $\lambda_{\max}(A)$ for the largest eigenvalue of a Hermitian operator $A$.

\begin{proof}[Proof of Theorem~\ref{thm:general-composition-law}]
\textit{Upper bound.---} The definitions of $\mathsf S$ and $\mathsf D$ give $E=(I+\mathsf S+\mathsf D)/2$ and $I-F=(I-\mathsf S+\mathsf D)/2$. Consequently, for every Hermitian operator $L$,
\begin{equation}
 \mathcal W-1
 =\frac12\Tr[(\rho_1-\rho_2)(\mathsf S+L)]
+\frac12\Tr[\rho_1(\mathsf D-L)] +\frac12\Tr[\rho_2(\mathsf D+L)].
 \label{eq:general-composition-upper-bound-identity}
\end{equation}
The terms containing $L$ cancel identically. Trace-norm duality, Eq.~\eqref{eq:222-quantum-distinguishability-constraints2}, and $\Tr(\rho A)\leq\lambda_{\max}(A)$ for every density operator $\rho$ and Hermitian operator $A$ imply
\begin{equation}
 \mathcal W-1
 \leqslant a\|\mathsf S+L\|_\infty
 +\frac12\lambda_{\max}(\mathsf D-L)
 +\frac12\lambda_{\max}(\mathsf D+L).
 \label{eq:general-composition-upper-bound-with-L}
\end{equation}
We will choose $L$ so that both largest eigenvalues are at most $c\in[b,1]$, and use Lemma~\ref{lem:general-composition-operator-interval} to bound $\|\mathsf S+L\|_\infty$.

The effect inequalities $E\preceq I$ and $F\succeq0$ are equivalent to
\begin{equation}
 -(I-\mathsf D)\preceq \mathsf S\preceq I-\mathsf D.
 \label{eq:general-composition-X-order-interval}
\end{equation}
It follows that there is a Hermitian contraction $K$ such that
\begin{equation}
 \mathsf S=(I-\mathsf D)^{1/2}K(I-\mathsf D)^{1/2}.
 \label{eq:general-composition-X-factorization}
\end{equation}
This factorization also holds when $I-\mathsf D$ is singular. Write $\ker(I-\mathsf D)$ for its null space and take $w$ in that space. Equation~\eqref{eq:general-composition-X-order-interval} implies $I-\mathsf D+\mathsf S\succeq0$ and $I-\mathsf D-\mathsf S\succeq0$. Their quadratic forms on $w$ are $\langle w,\mathsf S w\rangle$ and $-\langle w,\mathsf S w\rangle$, respectively. Since both are nonnegative, both equal zero. A positive operator whose quadratic form vanishes on a vector annihilates that vector. Hence $(I-\mathsf D+\mathsf S)w=(I-\mathsf D-\mathsf S)w=0$, and subtraction gives $\mathsf S w=0$. On $\ker(I-\mathsf D)^\perp$, define $K=(I-\mathsf D)^{-1/2}\mathsf S(I-\mathsf D)^{-1/2}$. Eq.~\eqref{eq:general-composition-X-order-interval} implies
\begin{equation}
 -I\preceq K\preceq I.
 \label{kbound}
\end{equation}
Taking $K=0$ on $\ker(I-\mathsf D)$ proves Eq.~\eqref{eq:general-composition-X-factorization} in the singular case.

Fix $c\in[b,1]$. The constraint $\|\mathsf D\|_\infty\leq b$ ensures that $cI-\mathsf D\succeq0$. Choose
\begin{equation}
 L:=-(cI-\mathsf D)^{1/2}K(cI-\mathsf D)^{1/2}.
 \label{eq:general-composition-L-choice}
\end{equation}
The inequalities in Eq.~\eqref{kbound} imply
\begin{equation}
 -(cI-\mathsf D)\preceq L\preceq cI-\mathsf D.
 \label{eq:general-composition-L-order}
\end{equation}
It follows that $\mathsf D-L\preceq cI$ and $\mathsf D+L\preceq cI$, so $\lambda_{\max}(\mathsf D-L)\leq c$ and $\lambda_{\max}(\mathsf D+L)\leq c$. Lemma~\ref{lem:general-composition-operator-interval} also gives
\begin{equation}
 \|\mathsf S+L\|_\infty \leqslant\sqrt{1-b^2} -\sqrt{c^2-b^2}.
 \label{eq:general-composition-X-plus-L-bound}
\end{equation}
Applying $\lambda_{\max}(\mathsf D\pm L)\leq c$ from Eq.~\eqref{eq:general-composition-L-order} and the norm estimate in Eq.~\eqref{eq:general-composition-X-plus-L-bound} to Eq.~\eqref{eq:general-composition-upper-bound-with-L} gives, for every $c\in[b,1]$,
\begin{equation}
 \mathcal W-1\leqslant c+a
 \left(\sqrt{1-b^2} -\sqrt{c^2-b^2}\right).
 \label{eq:general-composition-one-parameter-bound}
\end{equation}
For angles in $[0,\pi/2]$, the function $\sin\theta$ is increasing and $\cos\theta_P=\sin(\pi/2-\theta_P)$. Thus the region up to and including the threshold in Theorem~\ref{thm:general-composition-law} can be written as
\begin{equation}
 \theta_P+\theta_M\leq\frac\pi2\quad\Longleftrightarrow\quad b\leq\sqrt{1-a^2}\quad\Longleftrightarrow\quad a^2+b^2\leq1.
 \label{eq:general-composition-below-circle-condition}
\end{equation}
In this region, for $a,b>0$, the right-hand side of Eq.~\eqref{eq:general-composition-one-parameter-bound} is convex in $c$. Setting its derivative to zero gives the minimizing choice
\begin{equation}
 c=\frac{b}{\sqrt{1-a^2}}.
 \label{eq:general-composition-optimal-c}
\end{equation}
This choice of $c$ lies within $[b,1]$, as required. Moreover,
\begin{equation}
 \sqrt{c^2-b^2}
 =\frac{ab}
 {\sqrt{1-a^2}}.
 \label{eq:general-composition-optimal-c-radical}
\end{equation}
Eq.~\eqref{eq:general-composition-one-parameter-bound} therefore becomes
\begin{align}
 \mathcal W-1
 \leqslant a\sqrt{1-b^2}
 +b\sqrt{1-a^2}=\sin(\theta_P+\theta_M).
 \label{eq:general-composition-final-upper-bound-below-circle}
\end{align}
If $a=0$, the same inequality follows from Eq.~\eqref{eq:general-composition-one-parameter-bound} by choosing $c=b$. For $b=0$, choosing $c=0$ gives $\mathcal W-1\leq a$, including at $a=1$. When $\theta_P+\theta_M\geq\pi/2$, the algebraic bound gives $\mathcal W\leq2$. The two bounds agree at $\theta_P+\theta_M=\pi/2$.

This proves the upper bound in Theorem~\ref{thm:general-composition-law}.

\textit{Attainment.---} For $\theta_P+\theta_M\leq\pi/2$, the two pure qubit states are
\begin{equation}
 \rho_1=\tfrac12(I+\cos\theta_P\,Z+\sin\theta_P\,X),\qquad
 \rho_2=\tfrac12(I+\cos\theta_P\,Z-\sin\theta_P\,X).
 \label{eq:general-composition-optimal-qubits}
\end{equation}
For the two projective measurements $M_1=\{E,I-E\}$ and $M_2=\{F,I-F\}$, we choose
\begin{equation}
 E=\tfrac12(I+\cos\theta_M\,X+\sin\theta_M\,Z),\qquad
 F=\tfrac12(I+\cos\theta_M\,X-\sin\theta_M\,Z).
 \label{eq:general-composition-optimal-projective-effects}
\end{equation}
The differences are $\rho_1-\rho_2=\sin\theta_P\,X$ and $E-F=\sin\theta_M\,Z$, so both discrimination bounds are attained, with
\begin{equation}
 \tfrac12\|\rho_1-\rho_2\|_1=\sin\theta_P,\qquad
 \|E-F\|_\infty=\sin\theta_M.
 \label{eq:attaining-qubit-cap-values}
\end{equation}
The Bloch vectors of $\rho_1$ and $E$ have inner product $\sin\theta_P\cos\theta_M+\cos\theta_P\sin\theta_M$, as do those of $\rho_2$ and $I-F$. The Born rule gives
\begin{equation}
 \Tr(\rho_1 E)=\Tr[\rho_2(I-F)]
 =\tfrac12[1+\sin(\theta_P+\theta_M)].
 \label{eq:attaining-qubit-witness-terms}
\end{equation}
Adding these two probabilities gives the first branch of Eq.~\eqref{eq:general-composition-piecewise-law}.

For $\theta_P+\theta_M\geq\pi/2$, the same preparations give $\mathcal W=2$ with the effects
\begin{equation}
 E=\rho_1,\qquad F=I-\rho_2.
 \label{eq:general-composition-perfect-effects}
\end{equation}
In this case $E-F=\rho_1+\rho_2-I=\cos\theta_P\,Z$. The measurement constraint holds because
\begin{equation}
 \|E-F\|_\infty=\cos\theta_P\leq\sin\theta_M.
 \label{eq:general-composition-perfect-measurement-cap}
\end{equation}
The preparation discrimination probability still equals $D_P$. The measurement discrimination probability equals $(1+\cos\theta_P)/2$, which attains $D_M$ on the common boundary and is strictly smaller for $\theta_P+\theta_M>\pi/2$. These constructions prove attainability throughout the domain of Theorem~\ref{thm:general-composition-law}.
\end{proof}

\subsection{Quantum violations of the bound in Eq.~(\ref{eq:222-classical-bound})}\label{supp: quantum violation}

We compare $\mathcal W_Q^{\max}$ with the bound in Eq.~\eqref{eq:222-classical-bound} evaluated at the prescribed upper bounds $(D_P,D_M)$, whether or not an optimizing realization attains both bounds. At every interior pair, a qubit realization satisfying these bounds gives a positive excess.
\begin{smcorollary}[Strict quantum violation]
\label{cor:general-composition-open-violation}
For every $1/2<D_P<1$ and $1/2<D_M<1$,
\begin{equation}
 \mathcal W_Q^{\max}>2-4(1-D_P)(1-D_M).
 \label{eq:general-composition-strict-violation}
\end{equation}
For $\theta_P+\theta_M\leq\pi/2$, the exact additive excess is
\begin{align}
 \mathcal W_Q^{\max}-[2-4(1-D_P)(1-D_M)]
 &=\sin(\theta_P+\theta_M)-\sin\theta_P-\sin\theta_M
 +\sin\theta_P\sin\theta_M.
 \label{eq:general-composition-exact-gap}
\end{align}
For $\theta_P+\theta_M\geq\pi/2$, it is
\begin{equation}
 \mathcal W_Q^{\max}-[2-4(1-D_P)(1-D_M)]
 =(1-\sin\theta_P)(1-\sin\theta_M).
 \label{eq:general-composition-exact-gap-second-branch}
\end{equation}
\end{smcorollary}
\begin{proof}
In the second branch both factors in Eq.~\eqref{eq:general-composition-exact-gap-second-branch} are positive when $D_P,D_M<1$. In the first branch, expanding $\sin(\theta_P+\theta_M)$ gives
\begin{align}
 &\mathcal W_Q^{\max}-[2-4(1-D_P)(1-D_M)]\nonumber\\
 &\qquad=\sin\theta_P\sin\theta_M
 \left[1-\frac{1-\cos\theta_P}{\sin\theta_P}
          -\frac{1-\cos\theta_M}{\sin\theta_M}\right].
 \label{eq:general-composition-gap-factorization}
\end{align}
Both prescribed angles lie strictly between $0$ and $\pi/2$. For $j=P,M$, the half-angle identity gives
\begin{equation}
 \frac{1-\cos\theta_j}{\sin\theta_j}
 =\frac{\sin\theta_j}{1+\cos\theta_j}
 =\tan(\theta_j/2).
 \label{eq:general-composition-half-angle-identities}
\end{equation}
Since $\theta_P+\theta_M\leq\pi/2$, the tangent addition identity gives
\begin{equation}
 \tan(\theta_P/2)+\tan(\theta_M/2)
 <\tan[(\theta_P+\theta_M)/2]\leq1.
 \label{eq:general-composition-half-angle-sum}
\end{equation}
The first inequality is strict because both tangent factors are positive. Equations~\eqref{eq:general-composition-gap-factorization}, \eqref{eq:general-composition-half-angle-identities} and~\eqref{eq:general-composition-half-angle-sum} together show that the exact additive excess is strictly positive.
\end{proof}

On the boundary of $[1/2,1]^2$, Eqs.~\eqref{eq:general-composition-exact-gap} and~\eqref{eq:general-composition-exact-gap-second-branch} show that the quantum maximum equals the right-hand side of Eq.~\eqref{eq:222-classical-bound}.

\subsection{Largest additive excess and comparison with the Pauli example}
\label{supp:largest-unrestricted-excess}

We now maximize $\mathcal W_Q^{\max}-[2-4(1-D_P)(1-D_M)]$ over the prescribed bounds $D_P,D_M\in[1/2,1]$. The quantum maximum at each pair already includes all finite-dimensional realizations with unrestricted quantum discrimination.

\begin{smproposition}[Largest unrestricted quantum excess]
\label{prop:general-composition-maximal-gap}
Let $c_\star$ be the unique root in $(1/\sqrt2,1)$ of
\begin{equation}
 5c^3+c^2-3c-1=0,
 \label{eq:general-composition-maximal-gap-cubic}
\end{equation}
and define
\begin{equation}
 D_\star:=\frac12\left(1+\sqrt{1-c_\star^2}\right).
 \label{eq:general-composition-optimal-distinguishability}
\end{equation}
The function $\mathcal W_Q^{\max}-[2-4(1-D_P)(1-D_M)]$ has a unique global maximum over $[1/2,1]^2$ at $D_P=D_M=D_\star$. Its value is
\begin{align}
 \Delta_\star
 &=(1-c_\star)\left(1+c_\star-2\sqrt{1-c_\star^2}\right)\nonumber\\
 &=(1-c_\star)\left(5c_\star-1-\frac2{c_\star}\right).
 \label{eq:general-composition-maximal-gap-value}
\end{align}
\end{smproposition}

\begin{proof}
The excess is continuous on the compact square $[1/2,1]^2$, so it attains a global maximum. We first find the interior stationary points in the region $\theta_P+\theta_M<\pi/2$. We then compare their values with the boundary and with the region where $\mathcal W_Q^{\max}=2$.

\textit{Interior of the first region.---} In terms of the angles in Theorem~\ref{thm:general-composition-law}, the discrimination bounds are
\begin{equation}
 D_P=\tfrac12(1+\sin\theta_P),\qquad
 D_M=\tfrac12(1+\sin\theta_M).
 \label{eq:general-composition-gap-angles}
\end{equation}
Each bound increases strictly with its angle on $[0,\pi/2]$, so we may maximize over $\theta_P,\theta_M$ instead. We first consider $\theta_P+\theta_M\leq\pi/2$, where Eq.~\eqref{eq:general-composition-exact-gap} gives
\begin{equation}
 g(\theta_P,\theta_M)
 :=\sin(\theta_P+\theta_M)-\sin\theta_P-\sin\theta_M
 +\sin\theta_P\sin\theta_M.
 \label{eq:general-composition-gap-angle-function}
\end{equation}
At an interior stationary point,
\begin{align}
 0&=\partial_{\theta_P} g
 =\cos(\theta_P+\theta_M)-\cos\theta_P(1-\sin\theta_M),
 \nonumber\\
 0&=\partial_{\theta_M} g
 =\cos(\theta_P+\theta_M)-\cos\theta_M(1-\sin\theta_P).
 \label{eq:general-composition-gap-stationarity}
\end{align}
Equating the two expressions for $\cos(\theta_P+\theta_M)$ yields
\begin{equation}
 \cos\theta_P(1-\sin\theta_M)
 =\cos\theta_M(1-\sin\theta_P).
 \label{eq:general-composition-gap-stationary-relation}
\end{equation}
Every factor in Eq.~\eqref{eq:general-composition-gap-stationary-relation} is positive in the interior. Therefore,
\begin{equation}
 \frac{\cos\theta_P}{1-\sin\theta_P}
 =\frac{\cos\theta_M}{1-\sin\theta_M}.
 \label{eq:general-composition-gap-monotone-ratio}
\end{equation}
For $0<t<\pi/2$, the identity $\cos t/(1-\sin t)=\tan(\pi/4+t/2)$ shows that this ratio is strictly increasing in $t$. Hence Eq.~\eqref{eq:general-composition-gap-monotone-ratio} implies $\theta_P=\theta_M$.

Writing $\theta_P=\theta_M=t$ on the diagonal gives $0<t<\pi/4$ and $1/2<D_P=D_M<(1+1/\sqrt2)/2$. Differentiation gives
\begin{equation}
 \frac{d}{dt}g(t,t)
 =2\bigl[\cos(2t)-\cos t+\sin t\cos t\bigr].
 \label{eq:general-composition-diagonal-gap-derivative}
\end{equation}
By symmetry, $\partial_{\theta_P} g(t,t)=\partial_{\theta_M} g(t,t)$. Since $\frac{d}{dt}g(t,t)$ is the sum of these two partial derivatives, a diagonal point is stationary if and only if this derivative vanishes. Let $c:=\cos t$. Any interior point on the diagonal satisfies $1/\sqrt2<c<1$, and its stationarity condition becomes
\begin{equation}
 c\sqrt{1-c^2}=(1-c)(2c+1).
 \label{eq:general-composition-diagonal-stationarity-c}
\end{equation}
Both sides of Eq.~\eqref{eq:general-composition-diagonal-stationarity-c} are positive for $1/\sqrt2<c<1$. Squaring is therefore reversible in this interval, and factorization gives
\begin{equation}
 (c-1)(5c^3+c^2-3c-1)=0.
 \label{eq:general-composition-squared-stationarity}
\end{equation}
The solution $c=1$ corresponds to a boundary point $D_P=D_M=1/2$. Let $P(c):=5c^3+c^2-3c-1$. For $1/\sqrt2<c<1$, the stationary points are therefore exactly the roots of $P(c)$. The derivative $P'(c)=15c^2+2c-3$ is positive in the interval $[1/\sqrt2,1]$, and
\begin{equation}
 P\left(\frac1{\sqrt2}\right)
 =-\frac12\left(1+\frac1{\sqrt2}\right)
 <0
 <P(1)=2.
 \label{eq:general-composition-cubic-endpoint-signs}
\end{equation}
The intermediate value theorem and strict monotonicity therefore imply that $P$ has exactly one root $c_\star\in(1/\sqrt2,1)$. Thus there is exactly one stationary point in the interior of the region defined by Eq.~\eqref{eq:general-composition-below-circle-condition}.

\textit{Boundary of the first region.---} We next maximize the excess on the boundary of the first region. On the two coordinate boundaries, $g(0,\theta_M)=g(\theta_P,0)=0$.

At $\theta_P+\theta_M=\pi/2$,
\begin{equation}
 g\left(\theta_P,\frac{\pi}{2}-\theta_P\right)
 =(1-\sin\theta_P)(1-\cos\theta_P).
 \label{eq:general-composition-gap-circle-boundary}
\end{equation}
Differentiating gives
\begin{equation}
 \frac{d}{d\theta_P}
 g\left(\theta_P,\frac{\pi}{2}-\theta_P\right)
 =
 (\sin\theta_P-\cos\theta_P)
 (1-\sin\theta_P-\cos\theta_P).
 \label{eq:general-composition-gap-circle-boundary-derivative}
\end{equation}
For $0<\theta_P<\pi/2$, the second factor in Eq.~\eqref{eq:general-composition-gap-circle-boundary-derivative} is negative. The first factor is negative for $\theta_P<\pi/4$ and positive for $\theta_P>\pi/4$. Hence the function in Eq.~\eqref{eq:general-composition-gap-circle-boundary} increases up to $\theta_P=\pi/4$ and decreases thereafter. Its maximum along this boundary is $(1-1/\sqrt2)^2$, attained at $D_P=D_M=\frac12(1+1/\sqrt2)$.

\textit{Second region.---} In the second region of Theorem~\ref{thm:general-composition-law}, the additive excess in Eq.~\eqref{eq:general-composition-exact-gap-second-branch} is $(1-\sin\theta_P)(1-\sin\theta_M)$. This expression is nonincreasing in each angle. For $\theta_P+\theta_M>\pi/2$, replacing $\theta_M$ by $\pi/2-\theta_P\leq\theta_M$ therefore cannot decrease the excess. The maximum over the second region is consequently attained on its common boundary with the first region and equals $(1-1/\sqrt2)^2$.

At $D_P=D_M=4/5$, the corresponding angles satisfy $\sin\theta_P=\sin\theta_M=3/5$ and $\cos\theta_P=\cos\theta_M=4/5$, giving $g(\theta_P,\theta_M)=3/25>(1-1/\sqrt2)^2$. Every global maximizer therefore lies in the interior of the first region. Since that interior has exactly one stationary point, $D_P=D_M=D_\star$ is the unique global maximizer. Equation~\eqref{eq:general-composition-diagonal-stationarity-c} gives
\begin{equation}
 \sqrt{1-c_\star^2}
 =\frac{(1-c_\star)(2c_\star+1)}{c_\star}.\label{eq:general-composition-optimal-sine}
\end{equation}
At $t_\star:=\arccos c_\star$, the maximum is $g(t_\star,t_\star)=(1-c_\star)(1+c_\star-2\sqrt{1-c_\star^2})$. Using Eq.~\eqref{eq:general-composition-optimal-sine}, the second factor becomes $5c_\star-1-2/c_\star$. This gives both expressions for $\Delta_\star$ in Eq.~\eqref{eq:general-composition-maximal-gap-value}.
\end{proof}

Numerically, $c_\star\approx0.823506334$ and $D_\star\approx0.783653538$. At these bounds, $\mathcal W_Q^{\max}\approx1.934361940$ and the bound in Eq.~\eqref{eq:222-classical-bound} is approximately $1.812776833$, giving
\begin{equation}
 \Delta_\star\approx0.121585107.
 \label{eq:general-composition-maximal-gap-numerical}
\end{equation}

At this maximizing pair, the qubit construction in Eqs.~\eqref{eq:general-composition-optimal-qubits} and~\eqref{eq:general-composition-optimal-projective-effects} has $D_P^{\mathrm{Q}}=D_P$ and $D_M^{\mathrm{Q}}=D_M$. Hence $\Delta_\star$ is also the largest excess over the bound in Eq.~\eqref{eq:222-classical-bound} evaluated at the actual unrestricted quantum discrimination probabilities of any finite-dimensional realization.

We next keep the Pauli preparations and measurements in Eq.~\eqref{eq:maximal-stabilizer-pair} fixed and change only the allowed discrimination procedures. Arbitrary quantum measurements are now allowed for preparation discrimination, and arbitrary quantum probes, retained references, and final measurements are allowed for measurement discrimination. The preparations have squared overlap $1/2$. For the measurements, $E-F=(A+B)/2$, and anticommutation gives $(A+B)^2=2I$. Substituting the trace distance of the two pure preparations and $\|E-F\|_\infty=1/\sqrt2$ into Eq.~\eqref{eq:letter-quantum-pm-discrimination} gives
\begin{equation}
 D_P^{\mathrm{Q}}=\frac12\left(1+\frac1{\sqrt2}\right),
 \qquad
 D_M^{\mathrm{Q}}=\frac12\left(1+\frac1{\sqrt2}\right).
 \label{eq:stabilizer-unrestricted-quantum-distinguishabilities}
\end{equation}
The witness value remains $\mathcal W=2$. Its excess over the bound in Eq.~\eqref{eq:222-classical-bound} evaluated at these larger operational discrimination probabilities is $4(1-D_P^{\mathrm{Q}})(1-D_M^{\mathrm{Q}})=(1-1/\sqrt2)^2$.

\begin{smcorollary}[The fixed Pauli realization and the maximum violation under unrestricted quantum discrimination]
\label{cor:stabilizer-unrestricted-gap-comparison}
For the $k=1$ realization in Eq.~\eqref{eq:maximal-stabilizer-pair}, the excess over the bound in Eq.~\eqref{eq:222-classical-bound} evaluated at its actual operational discrimination probabilities is $(1-1/\sqrt2)^2$ under unrestricted quantum discrimination and $1/4$ under stabilizer discrimination. Optimizing this excess over all finite-dimensional quantum realizations under unrestricted quantum discrimination gives $\Delta_\star$, with
\begin{equation}
 \left(1-\frac1{\sqrt2}\right)^2
 <\Delta_\star<\frac14.
 \label{eq:stabilizer-exact-gap-comparison}
\end{equation}
\end{smcorollary}
\begin{proof}
The discrimination probabilities in Eq.~\eqref{eq:stabilizer-unrestricted-quantum-distinguishabilities} correspond to $\theta_P=\theta_M=\pi/4$. The unique maximizer in Proposition~\ref{prop:general-composition-maximal-gap} lies in the interior $\theta_P+\theta_M<\pi/2$. The two points are therefore distinct, proving the first strict inequality. For the second inequality, equality in Eq.~\eqref{eq:universal-222-gap-bound} would require $D_P^{\mathrm{Q}}=D_M^{\mathrm{Q}}=3/4$ and $\mathcal W=2$. At these distinguishabilities, Theorem~\ref{thm:general-composition-law} instead gives $\mathcal W_Q^{\max}=1+\sqrt3/2<2$.
\end{proof}

The preparations and anticommuting Pauli measurements in Theorem~\ref{thm:stabilizer-pair-activation} also violate Eq.~\eqref{eq:222-classical-bound} when discrimination allows arbitrary quantum probes and measurements. Write $s:=|\langle\psi|\phi\rangle|^2\in(0,1)$. For this pure pair, $\|\rho_1-\rho_2\|_1=2\sqrt{1-s}$. Eq.~\eqref{eq:letter-quantum-pm-discrimination} therefore gives
\begin{equation}
 D_P^{\mathrm{Q}}=\frac{1+\sqrt{1-s}}2,\qquad
 D_M^{\mathrm{Q}}=\frac{1+1/\sqrt2}2.
 \label{eq:general-stabilizer-pair-unrestricted-values}
\end{equation}
The second equality follows from $(A+B)^2=2I$ for the anticommuting Pauli operators in that construction. Since $\mathcal W=2$, the additive excess is
\begin{equation}
 \bigl(1-\sqrt{1-s}\bigr)\bigl(1-1/\sqrt2\bigr)>0.
 \label{eq:general-stabilizer-pair-unrestricted-excess}
\end{equation}
Thus no ontological model of these probabilities preserves both unrestricted quantum discrimination limits.

The value $1/4$ is both the global maximum excess for stabilizer realizations with stabilizer discrimination and the universal operational upper bound on this excess. The smaller value $\Delta_\star$ is the global maximum when the realizations and discrimination procedures are both unrestricted within quantum theory. A stabilizer realization satisfying given stabilizer discrimination bounds need not satisfy the same numerical bounds under unrestricted quantum discrimination.

At fixed numerical bounds, the functions $\mathcal W_{\mathrm{STAB}}^{\max}$ and $\mathcal W_Q^{\max}$ have no fixed ordering over $[1/2,1]^2$. At $D_P=D_M=3/4$, Eqs.~\eqref{eq:letter-stabilizer-maximum} and~\eqref{eq:general-composition-piecewise-law} give
\begin{equation}
 \mathcal W_{\mathrm{STAB}}^{\max}=2
 >1+\frac{\sqrt3}{2}=\mathcal W_Q^{\max}.
 \label{eq:stabilizer-quantum-ordering-equal-bounds}
\end{equation}
At $(D_P,D_M)=(9/10,3/5)$, we have $\sin\theta_P=4/5$ and $\sin\theta_M=1/5$, and Eqs.~\eqref{eq:letter-stabilizer-maximum} and~\eqref{eq:general-composition-piecewise-law} give
\begin{equation}
 \mathcal W_{\mathrm{STAB}}^{\max}=\frac{46}{25}
 <1+\frac{8\sqrt6+3}{25}=\mathcal W_Q^{\max}.
 \label{eq:stabilizer-quantum-ordering-unequal-bounds}
\end{equation}
At this second pair of bounds, the right-hand side of Eq.~\eqref{eq:222-classical-bound} is also $46/25$. Thus the stabilizer maximum has zero excess there, while the quantum maximum has positive excess. At each numerical pair, both maxima are compared with the same bound in Eq.~\eqref{eq:222-classical-bound}, so the two examples also reverse the ordering of their additive excesses. Although $\mathcal W_{\mathrm{STAB}}^{\max}\geq\mathcal W_Q^{\max}$ along $D_P=D_M$, this ordering does not extend to the full parameter square.

\subsection{Quantum realizations with commuting preparations or commuting measurements}
\label{supp:commuting-preparations-or-measurements}
Let $E_1=E$ and $E_2=F$. If the preparations commute, choose a common eigenbasis $\{\ket{k}\}$ for $\rho_1,\rho_2$. If the effects commute, choose a common eigenbasis for $E,F$. In either case one factor in $\Tr(\rho_xE_y)$ is diagonal in the chosen basis, so $p(1|x,y)=\sum_k\bra{k}\rho_x\ket{k}\bra{k}E_y\ket{k}$. The diagonal entries give normalized preparation probabilities and valid outcome-$1$ response functions. By Eqs.~\eqref{dis_p} and~\eqref{dm_cons}, the success probabilities with access to $k$ are
\begin{align}
 D_P^\Lambda
 &=\tfrac12+\tfrac14\sum_k|\bra{k}(\rho_1-\rho_2)\ket{k}|
 \leq D_P^{\mathrm{Q}},
 \label{eq:letter-commuting-preparation-bound}\\
 D_M^\Lambda
 &=\tfrac12\!\left(1+\max_k|\bra{k}(E-F)\ket{k}|\right)
 \leq D_M^{\mathrm{Q}} .
 \label{eq:letter-commuting-measurement-bound}
\end{align}
The first inequality follows because measuring in the chosen basis and guessing from the result is a test of the preparations. The second follows because the absolute expectation of $E-F$ in any basis state is at most $\|E-F\|_\infty$. Consequently, if either pair commutes, the model obeys both prescribed bounds and Eq.~\eqref{eq:222-classical-bound} follows. Both inequalities are equalities for the diagonal qubit realization of the two-state model in Section~\ref{app: thm1_model}. Indeed, the diagonal entries of $\rho_1-\rho_2$ are $(\sin\theta_P,-\sin\theta_P)$ and those of $E-F$ are $(\sin\theta_M,0)$. Equation~\eqref{eq:letter-quantum-pm-discrimination} gives $D_P^{\mathrm{Q}}=D_P$ and $D_M^{\mathrm{Q}}=D_M$. The selected outcome probabilities are $1$ and $1-(1-\sin\theta_P)(1-\sin\theta_M)$, so their sum attains Eq.~\eqref{eq:222-classical-bound}.

\section{Exact robustness under preparation and measurement depolarization}
\label{app:two-preparation-noise}

\subsection{Depolarized Pauli preparations and measurements}

We now vary the noise in a fixed family of Pauli preparations and measurements. Let $v,w\in[0,1]$ and consider the two witness preparations and two binary measurements
\begin{equation}
\begin{aligned}
 \rho_1(v)&=\frac{I+vZ}{2},&
 \rho_2(v)&=\frac{I+vX}{2},\\
 E(w)&=\frac{I+wZ}{2},&
 F(w)&=\frac{I-wX}{2},\\
 M_1(w)&=\{E(w),I-E(w)\},&
 M_2(w)&=\{F(w),I-F(w)\}.
\end{aligned}
\label{eq:noise-family}
\end{equation}
The preparation undergoes the depolarizing channel $\rho\mapsto v\rho+(1-v)I/2$: with probability $1-v$, the state is replaced by $I/2$. Independently, with probability $1-w$, the result of the ideal Pauli measurement is replaced by a uniformly random label in $\{1,2\}$. This label is independent of the state and of which measurement is performed. The experiment does not reveal whether either replacement occurred. Thus $v=w=1$ gives the ideal devices, whereas $v=0$ or $w=0$ removes the respective preparation or measurement distinction. Each noisy preparation is a stabilizer mixture, and each noisy measurement is a Pauli measurement followed by classical randomization. The other preparations, measurements, and ancillary operations available for discrimination remain ideal.

\begin{smproposition}[Discrimination values for the noisy pair]
\label{prop:noise-operational-values}
For equal priors, the experiment in Eq.~\eqref{eq:noise-family} has
\begin{equation}
\begin{aligned}
 D_P^{\mathrm{STAB}}(v)&=\frac12+\frac v4,\\
 D_M^{\mathrm{STAB}}(w)&=D_{M,\mathrm{ass}}^{\mathrm{STAB}}(M_1(w),M_2(w))
          =\frac12+\frac w4,\\
 \bigl[p(1|x,y)\bigr]_{x,y}
 &=\begin{pmatrix}(1+vw)/2&1/2\\[1mm]1/2&(1-vw)/2\end{pmatrix},
 \qquad \mathcal W=1+vw.
\end{aligned}
\label{eq:noise-operational-values}
\end{equation}
Preparation discrimination allows the finite ancillary and adaptive stabilizer procedures of Lemma~\ref{lem:stabilizer-discrimination}. Measurement discrimination also permits the retained-reference access of Section~\ref{app:assisted-measurement-discrimination}.
\end{smproposition}
\begin{proof}
The state difference is $\rho_1(v)-\rho_2(v)=v(Z-X)/2$. Lemma~\ref{lem:stabilizer-discrimination} shows that measuring one of $X,Y,Z$ and choosing a guess from its outcome is optimal among all finite stabilizer procedures. Measuring $X$ or $Z$ gives success $1/2+v/4$, whereas measuring $Y$ gives $1/2$. Randomization cannot improve the maximum. This gives $D_P^{\mathrm{STAB}}(v)$ in Eq.~\eqref{eq:noise-operational-values}, including $v=0$.

For unassisted measurement discrimination, $E(w)-F(w)=w(Z+X)/2$. The maximum absolute expectation of $Z+X$ over stabilizer probes is one, so $D_M^{\mathrm{STAB}}(w)=1/2+w/4$. To cover retained references, write the two channels as
\begin{equation}
 \mathcal M_y^{(w)}=w\mathcal M_y^{(1)}+(1-w)\mathcal N,
 \qquad
 \mathcal N(T)=\Tr(T)\frac{\ket1\bra1+\ket2\bra2}{2}.
 \label{eq:noise-common-channel-decomposition}
\end{equation}
The channel $\mathcal N$ is the same for both hidden labels. For any fixed one-use strategy $\mathsf T$, its success probability is linear in the inserted channel. When that channel is $\mathcal N$, the entire observation is independent of $y$, including the retained reference and all classical histories. Equal priors therefore give success $1/2$. Consequently,
\begin{equation}
 p_{\mathrm{succ}}(w;\mathsf T)
 =\frac12+w\left[p_{\mathrm{succ}}(1;\mathsf T)-\frac12\right].
 \label{eq:noise-strategy-scaling}
\end{equation}
The class of allowed strategies is independent of $w$. Proposition~\ref{prop:assisted-stabilizer-measurements} and $w\geq0$ therefore imply that its optimum is $1/2+w/4$. The unassisted probe $\ket0$ already attains this value. Finally, direct Born-rule evaluation gives the table in Eq.~\eqref{eq:noise-operational-values} and $\mathcal W=1+vw$.
\end{proof}

\subsection{Exact model threshold for the noisy probability table}

Set the prescribed ontological bounds equal to the actual stabilizer discrimination probabilities in Proposition~\ref{prop:noise-operational-values}:
\begin{equation}
 D_P:=\frac12+\frac v4,\qquad D_M:=\frac12+\frac w4.
 \label{eq:noise-prescribed-caps}
\end{equation}
These numerical bounds come from optimizing over the allowed stabilizer discrimination procedures. We ask whether the complete probability table in Eq.~\eqref{eq:noise-operational-values} admits an ontological model satisfying both bounds. An extension to all stabilizer preparations, measurements, or discrimination tests is not assumed.

\begin{smproposition}[Exact model threshold under stabilizer discrimination]
\label{prop:noise-exact-feasibility}
For $v,w\in[0,1]$ and the bounds in Eq.~\eqref{eq:noise-prescribed-caps}, the probability table in Eq.~\eqref{eq:noise-operational-values} admits an ontological model with $D_P^\Lambda\leq D_P$ and $D_M^\Lambda\leq D_M$ if and only if
\begin{equation}
 5vw\leq2v+2w.
 \label{eq:noise-feasibility-condition}
\end{equation}
The additive excess over the bound in Eq.~\eqref{eq:222-classical-bound} evaluated at these prescribed bounds is
\begin{equation}
 \mathcal W-\bigl[2-4(1-D_P)(1-D_M)\bigr]
 =\frac{5vw-2v-2w}{4}.
 \label{eq:noise-additive-excess}
\end{equation}
\end{smproposition}

\begin{proof}
Substituting Eq.~\eqref{eq:noise-prescribed-caps} and $\mathcal W=1+vw$ into Eq.~\eqref{eq:222-classical-bound} gives Eq.~\eqref{eq:noise-additive-excess}. Every model satisfying both ontological bounds must have nonpositive excess, proving necessity of Eq.~\eqref{eq:noise-feasibility-condition}.

For sufficiency, assume Eq.~\eqref{eq:noise-feasibility-condition} and define
\begin{equation}
 a:=\frac v2,\qquad
 d:=\min\left\{\frac w2,1-w\right\},\qquad
 t:=\frac{v(w-d)}{2-v}.
 \label{eq:noise-model-parameters}
\end{equation}
The denominator $2-v$ is at least one, so these expressions are defined on the whole parameter square. We first verify
\begin{equation}
 0\leq d\leq\min\{w/2,1-w\},\qquad
 0\leq t\leq w/2.
 \label{eq:noise-model-parameter-bounds}
\end{equation}
The definition of $d$ gives $0\leq d\leq w/2$ and $d\leq1-w$. Since $w-d\geq0$ and $2-v>0$, the definition of $t$ gives $t\geq0$. If $0\leq w\leq2/3$, then $d=w/2$ and $t=vw/[2(2-v)]\leq w/2$ because $v\leq1$. If $2/3\leq w\leq1$, then $d=1-w$, and
\begin{equation}
 t\leq\frac w2
 \quad\Longleftrightarrow\quad
 2v(2w-1)\leq w(2-v)
 \quad\Longleftrightarrow\quad
 5vw\leq2v+2w.
 \label{eq:noise-parameter-bound-equivalence}
\end{equation}
This is the assumed condition.

Construct a model on $\Lambda=\{\lambda_0,\lambda_1,\lambda_2\}$. Let $e(\lambda)$ and $f(\lambda)$ be the outcome-$1$ responses of $M_1(w)$ and $M_2(w)$, respectively. The preparation distributions and response functions are
\begin{equation}
\begin{array}{c|ccc}
 &\lambda_0&\lambda_1&\lambda_2\\\hline
 \mu_1&1-a&a&0\\
 \mu_2&1-a&0&a\\\hline
 e&(1+t)/2&(1+w+d)/2&(1-w+d)/2\\
 f&(1-t)/2&(1+w-d)/2&(1-w-d)/2
\end{array}.
\label{eq:noise-three-state-model}
\end{equation}
The preparation distributions are nonnegative and normalized. Since $w+d\leq1$ and $0\leq t\leq w/2$, all six response entries lie in $[0,1]$. The pointwise differences $e(\lambda_i)-f(\lambda_i)$, for $i=0,1,2$, are $t,d,d$, respectively. Therefore,
\begin{equation}
 D_P^\Lambda=\frac{1+a}{2}=\frac12+\frac v4,
 \qquad
 D_M^\Lambda=\frac12\left(1+\max\{t,d\}\right)
 \leq\frac12+\frac w4.
 \label{eq:noise-model-distinguishabilities}
\end{equation}
The identity
\begin{equation}
 (1-a)t=a(w-d)
 \label{eq:noise-model-reproduction-identity}
\end{equation}
then yields
\begin{equation}
\begin{aligned}
 p(1|1,1)&=\frac12+
       \frac{(1-a)t+a(w+d)}2=\frac{1+vw}{2},\\
 p(1|1,2)&=\frac12+
       \frac{-(1-a)t+a(w-d)}2=\frac12,\\
 p(1|2,1)&=\frac12+
       \frac{(1-a)t+a(-w+d)}2=\frac12,\\
 p(1|2,2)&=\frac12+
       \frac{-(1-a)t-a(w+d)}2=\frac{1-vw}{2}.
\end{aligned}
\label{eq:noise-model-full-table}
\end{equation}
Thus the model reproduces all four entries of Eq.~\eqref{eq:noise-operational-values} and satisfies both prescribed ontological bounds. This proves sufficiency for every $v,w\in[0,1]$ satisfying Eq.~\eqref{eq:noise-feasibility-condition}.
\end{proof}

For $v=w$, the excess over Eq.~\eqref{eq:222-classical-bound} is positive exactly when $v>4/5$. With sharp measurements ($w=1$), it is positive exactly when $v>2/3$. With pure witness preparations ($v=1$), it is positive exactly when $w>2/3$. These thresholds include retained-reference stabilizer measurement discrimination by Proposition~\ref{prop:noise-operational-values}. Whenever the corresponding strict inequality fails, the construction above reproduces the complete probability table while satisfying both ontological bounds.

These thresholds concern the depolarized Pauli family in Eq.~\eqref{eq:noise-family}. At the same discrimination upper bounds in Eq.~\eqref{eq:noise-prescribed-caps}, Theorem~\ref{thm:single-qubit-stabilizer-saturation} instead gives
\begin{equation}
 \begin{aligned}
 \mathcal W_{\mathrm{STAB}}^{\max}&=1+\frac{v+w}{2},\\
 \mathcal W_{\mathrm{STAB}}^{\max}
 -\bigl[2-4(1-D_P)(1-D_M)\bigr]&=\frac{vw}{4}.
 \end{aligned}
 \label{eq:noise-optimized-stabilizer-comparison}
\end{equation}
The construction in Table~\ref{tab:stabilizer-maximum-attainers} attains this maximum with the same actual stabilizer discrimination probabilities as the noisy devices. The optimized excess is positive for every $v,w>0$. The difference between the optimized witness value and that of the noisy family is $(v+w)/2-vw\geq0$, with equality only at $(v,w)=(0,0)$ and $(1,1)$. Whenever $v,w>0$ and the depolarized Pauli table admits a model satisfying both stabilizer discrimination bounds, there exist other stabilizer preparations and measurements with the same operational discrimination probabilities that violate Eq.~\eqref{eq:222-classical-bound}.

\subsection{The same preparations and measurements with arbitrary quantum discrimination procedures}

Keep the states and effects in Eq.~\eqref{eq:noise-family} fixed, and allow arbitrary quantum measurements for preparation discrimination and arbitrary quantum probes, retained references, and final quantum measurements for measurement discrimination. The preparation difference is $v(Z-X)/2$, and the outcome-$1$ effect difference is $w(Z+X)/2$. Applying Eq.~\eqref{eq:letter-quantum-pm-discrimination} to the noisy devices gives
\begin{equation}
 D_P^{\mathrm{Q}}=\frac12+\frac14\|\rho_1(v)-\rho_2(v)\|_1, \qquad
 D_M^{\mathrm{Q}}=\frac12(1+\|E(w)-F(w)\|_\infty).
 \label{eq:unrestricted-noise-discrimination-formulas}
\end{equation}
Therefore,
\begin{equation}
 D_P^{\mathrm{Q}}=\frac12+\frac{v}{2\sqrt2},\qquad
 D_M^{\mathrm{Q}}=\frac12+\frac{w}{2\sqrt2},\qquad
 \mathcal W=1+vw.
 \label{eq:unrestricted-noise-values}
\end{equation}
Evaluating the bound in Eq.~\eqref{eq:222-classical-bound} at these unrestricted quantum discrimination probabilities gives the excess
\begin{equation}
 \mathcal W-\bigl[2-4(1-D_P^{\mathrm{Q}})(1-D_M^{\mathrm{Q}})\bigr]
 =\frac32vw-\frac{v+w}{\sqrt2}.
 \label{eq:unrestricted-noise-excess}
\end{equation}
For this noisy family, the witness violates Eq.~\eqref{eq:222-classical-bound} at the actual unrestricted discrimination probabilities exactly when $3vw>\sqrt2(v+w)$. When $v=w$, this occurs exactly when $v>2\sqrt2/3\simeq0.942809$. With sharp measurements, $w=1$, it occurs exactly when $v>\sqrt2/(3-\sqrt2)\simeq0.891806$. With pure witness preparations, $v=1$, the same threshold applies to $w$. The excess is zero when $3vw=\sqrt2(v+w)$.

Equation~\eqref{eq:unrestricted-noise-excess} gives the violation for the particular devices in Eq.~\eqref{eq:noise-family}. For every $v,w>0$, Corollary~\ref{cor:general-composition-open-violation} guarantees a quantum realization with positive excess at the same unrestricted discrimination upper bounds. The necessary-and-sufficient model construction in Proposition~\ref{prop:noise-exact-feasibility} uses the stabilizer bounds in Eq.~\eqref{eq:noise-prescribed-caps}. We have not proved that every noisy probability table satisfying Eq.~\eqref{eq:222-classical-bound} at the unrestricted quantum values in Eq.~\eqref{eq:unrestricted-noise-values} admits a model with $D_P^\Lambda\leq D_P^{\mathrm{Q}}$ and $D_M^\Lambda\leq D_M^{\mathrm{Q}}$.

\bibliographystyle{unsrt}
\bibliography{ref}
\end{document}